\documentclass[preprint,12pt,authoryear]{elsarticle}

\usepackage{amssymb}
\usepackage{amsmath}
\usepackage{algorithm}
\usepackage{hyperref}
\usepackage{url}
\newtheorem{theorem}{Theorem}
\newtheorem{proposition}{Proposition}
\newtheorem{lemma}{Lemma}

\def\bZ{{\boldsymbol{Z}}}
\def\bz{{\boldsymbol{z}}}

\def\btheta{{\boldsymbol{\theta}}}
\journal{International Journal of Forecasting}

\begin{document}

\begin{frontmatter}



\title{A general Bayesian two-stage rating system for inferring teams and individuals from paired comparisons}


\author[1]{Robert Hsuan-Fu Hua} \ead{hh24c@fsu.edu} 

\author[2]{Ruby Chiu-Hsing Weng \corref{cor1}} \ead{chweng@nccu.edu.tw}

\cortext[cor1]{Corresponding author}

\affiliation[1]{organization={Department of Statistics, Florida State University}, postcode={FL 32304}, city={Tallahassee}, country={USA}}

\affiliation[2]{organization={Department of Statistics, National Chengchi University}, postcode={11605}, city={Taipei}, country={Taiwan}}			 

%% Abstract
\begin{abstract}
Learning how to rank has been the area of a renewed interest in the machine learning community. For ranking from paired comparisons, two popular rating systems are Elo and Glicko. These two systems and their variants have been successfully used by a variety of leagues organized around two-player games, and Elo is particular beloved because of its elegancy and interpretability. Therefore, though rating systems such as TrueSkill and TrueSkill2 have been proposed for multiple teams/players games, the problem of extending Elo to such scenarios remains of interest. In this paper, we propose a general Bayesian two-stage rating framework, where the first stage estimates team skills by employing a rating method such as Elo, Glicko, TrueSkill, and many others, and the second stage estimates individual skills through a simple team-individual relationship. Online games and sports data are used to illustrate the estimation and prediction of the proposed method. We find that, when team sizes are uneven, a common practice that defines the team skill as the sum of its members' strengths may be over-confident in predictions. For doubles sports data, we demonstrate that the proposed method substantially improves the prediction over the traditional methods.
\end{abstract}


\end{frontmatter}



\section{Introduction}

In the 1950s, Arpad Elo developed the Elo system \citep{elo1978} 
for rating tournament chess players. 
It is a probabilistic scheme that updates a player strength $\theta$ by
\begin{equation}
\hat{\theta}' = \hat{\theta} + K (s - \hat{p}),
\label{elo}
\end{equation}
where $K$ is some constant, $s=1$ if the player wins, 0.5 if a tie occurs, and 0 otherwise, and $\hat{p}$ is the approximate probability that the player defeats its opponent.
The idea behind the Elo system is to adjust a player's skill according to
the difference between the actual outcome $(s)$ and the expected outcome $\hat{p}$.
His system was intended as an improvement over a non-probabilistic method in use by
the US Chess Federation (USCF), and
afterwards this system and variants thereof have also been used successfully by 
the World Chess Federation (FIDE) and a variety of games and sports; 
see \cite{stef11} for a review of sport rating systems. 
The Elo update rule \eqref{elo} has been extended in various ways. 
%In view that \eqref{elo} assumes constant variance across players,
\cite{Glicko} proposed the first Bayesian rating system, Glicko,
which improves over Elo by incorporating the variability in parameter estimates
to account for the uncertainty in the player's skill. 
For sport games, many extended Elo by utilizing score differentials, or margins of victory; see \cite{koval2020}, \cite{ing21}, among others.

For rating of individuals from games with multiple teams and players, the TrueSkill system by \cite{RH06a} and the algorithms in \cite{wenglin} have been adapted by many commercially successful games; moreover, an advanced version Trueskill2 by \cite{minka2018trueskill}, which incorporates additional covariate information, is shown to perform much better. As Elo is beloved in the two-player games, the problem of extending Elo from singles games to doubles games 
is of great interest to many researchers and practitioners. 
A simple and direct way to answer this question is to treat each team as an entity and proceed to
apply the equation \eqref{elo} or the equations \eqref{glicko-1} and \eqref{glicko-2} below.
This approach, hereafter referred to as the traditional approach, in commonly used.
For instance, \cite{glick18} employed the traditional Elo and Glicko 
to rank beach volleyball teams, and found that these probabilistic schemes improved over
the point accumulation system in use by 
F\'ed\'eration Internationale de Volleyball (FIVB) in predicting match outcomes.
So, they proposed to use probabilistic rating systems for beach volleyball games.
The greater predictability of the systems, 
however, is not without its limitations.
One concern is its lack of individual ratings.
Unlike the point accumulation system that computes the FIVB points of players,
%and the sum of FIVB points for the teammates,
Elo and Glicko provide ranks only for teams.
Another concern is that it treats each team as 
entirely different from the other teams regardless of whether they share a player or not.
For an illustrative example, in the beach volleyball matches from 2007-2015,
the team Barbora Hermannova/Marketa Slukova has played against
Giulia Toti/Laura Giombini exactly once in 2015, 
but neither team has appeared before. So,
when these two teams played against each other in 2015, the traditional
approach treated them as two entirely new teams and assigned a
win probability of 0.5 to each of the two teams.
Yet all these four players have played several matches from 2007-2014,
but such information is ignored completely by the traditional approach.
% They also found that the teams Antunes/Franca and Antunes/Lima both rank high; 
% however, by treating these two teams as entirely different, their rating systems does not
% take advantage of Antunes being a member on both teams. 
The same problem happens in tennis doubles, especially for mixed doubles, where 
most partnerships are temporary. For instance, Serena Williams and Andy Murray 
teamed up just in Wimbledon in 2019 and made the third round.
The fact that both of them are top tennis players is completely overlooked.
One attempt for resolving these concerns might be to 
consider a team's ability as the sum or average of its members,
and incorporate this into the probabilistic rating systems.
%which is yet to be further explored.
Some ad hoc extensions of Elo for doubles games by averaging 
players' skills can be found on the Internet by practitioners.
%; see, for instance, Elo Challenge App\footnote{https://elosportschallenge.wordpress.com/category/elo-challenge-app/} % calculated Elo rating of players for singles and doubles games,
%and Tennis Abstract Website\footnote{http://www.tennisabstract.com/}.
%deployed a variation of Elo for doubles matches.

Actually, the idea of averaging or summing-up members' skills has been proposed
in the literature.
\cite{TKH04a,TKH06a} proposed algorithms to sum up members' skills and
infer individual skills from group comparisons, with applications to
classification problems in offline settings.
The sum-up approach was also used in \cite{RH06a} and \cite{wenglin}
for rating players from online games with multiple teams/players.
\cite{JEM08} incorporated neural networks with a paired comparison model for 
rating individual players from a two-team computer game, 
where they proposed to averaging players' strengths to take into account the unbalanced number 
of players in each team and unequal amount of time spent on the game. \cite{nikolenko2011new} and \cite{minka2018trueskill} have also considered the averaging approach and extended the message passing algorithm of \cite{RH06a} in several ways.
Since the simple average strength is the ratio of the sum to the team size, 
one may think that the average and the sum contain similar information and 
hence will perform similarly in data analysis. 
However, for games with uneven team sizes, a team with a larger sum of
strengths may turn out to have a smaller average strength;
thus, the information from the average strength and the total strength can be quite 
different.
As there is a growing number of online games with uneven team sizes,
the issue of choosing between the average and the sum deserves more research.
Take Small Teams and Large Teams data in \cite{RH06a} as examples - these two datasets
consist of game outcomes from uneven head-to-head games, 
where the authors defined the team score as the sum of individual scores and the team
strength as the sum of individual strengths, and assigned 
the team with a larger team score as winner.
With such definitions, teams with more members tend to have higher team scores, 
greater team strengths, and larger win probabilities. 
So, larger teams are much more likely to win, and defining the team strength as the total strength
can further assure that larger teams have a higher chance of being predicted as winners. 
%To keep the gameplay more fair, one may consider using the average score and the average strength.

This paper addresses the problem of rating teams and individual players from paired comparisons 
where the two competing teams may have uneven number of players. 
%The main contribution is three-fold.
We start with defining the team strength as a weighted sum of individual members' strengths, 
which includes the average strength and the total strength as special cases.
Next, we proceed to develop a general Bayesian two-stage rating framework -
the first stage updates teams' skills and the second stage updates individuals' skills 
through a simple team-individual relationship. 
The development can be viewed as an extension of \cite{wenglin}, but the focus of the
present paper is more on the two-stage structure so as to incorporate it with many 
existing rating systems, including Elo, TrueSkill, and many others.
Moreover, in addition to the use of a weighted strength, our theorem allows the skill 
to be updated after each game or a rating period. 
This flexibility makes it possible for our two-stage framework to be incorporated
with Glicko and its variants, where the skills are updated after a rating period. 
Then, we compare the average strength approach and the total strength approach.
For games with a fixed number of players in each team,
we show that these two approaches are equivalent
in terms of estimating win probabilities and predicting match outcomes.
Yet they can be quite different for games of uneven team size.
Our experiments on the aforementioned Small Teams and Large Teams data reveal that 
the total strength approach and the average strength approach perform quite differently in predicting games not won by larger teams.
%its prediction performance for games with even sizes is not as good.
%show that larger teams have a win probability of around 73\% when the team score is defined 
%as the sum of individual scores and the team strength is the sum of individual strengths.
%We also investigate the performance with the average score and the average strength.
When applying the two-stage-Elo and two-stage-Glicko to two
doubles matches sports data, our experiments show that 
the proposed two-stage method substantially improves over the traditional approach
in predicting game outcomes, 
especially when team-to-player ratio is high. 
The team-to-player ratio is defined as the ratio of the total number of distinct teams to 
the total numbers of distinct players in the data. 
For instance, for doubles matches with a total of $k$ distinct teams, if players 
never change their partnerships, then there will be $2k$ players
and hence the team-to-player ratio is 1/2; but
if individual players tend to team up with different partners,
then the team-to-player ratio would be larger. 
We test the significance of the prediction improvements by
the McNemar test for dependent proportions.
For an account of the test, we refer to \citet[Chapter 10]{agresti02};
see also \cite{diet98} for the use of the McNemar test in comparing prediction
performance of classifiers in machine learning areas.

The organization of the paper is as follows.
Section 2 reviews some probabilistic rating systems. %the Elo, the Glicko, and the method of \cite{wenglin}. 
Section 3 presents the proposed two-stage rating framework and shows how it can be 
combined with existing rating systems.
The main theoretical justification is based on 
the Woodroofe-Stein's identity \citep{wo:ve89}. 
Section 4 contains real applications and simulation studies.
Possible extensions and concluding remarks are given in Section 5. 
Appendixes provide a brief review of the Woodroofe-Stein's identity and some
theoretical proofs. 
We use the terms paired comparisons and head-to-head comparisons 
interchangeably throughout the paper. 

\section{Review of probabilistic rating systems} 
\label{review}
\subsection{Elo}
Elo rating system is the update rule \eqref{elo}.
The central idea of Elo is to think of a player's performance $X$ as a normal distribution.
With the normal probability distribution $X_i \sim N(\theta_i, \sigma^2)$, he is able to calculate 
$\hat{p}$ in \eqref{elo} as $P(X_i > X_j)$, the approximate probability that player $i$ defeats its opponent $j$.
Though the original Elo update uses normal probability distribution, 
many have switched it to the logistic distribution as the calculation
is simpler and some practical applications found that it may slightly improve
the prediction.
Specifically, the most used win probability of $i$ over $j$ is specified as
\begin{align}
p_{ij}=P(i \mbox{ beats } j|\theta_i, \theta_j)=\frac{1}{1+ 10^{-(\theta_i -\theta_j)/400}} = \frac{1}{1+e^{-b(\theta_{i} - \theta_{j})}}, b = \log(10)/400.
\label{BT}
\end{align}
This win probability is obtained by assuming that the performance difference $X_i - X_j$ follows a logistic distribution. It is also a reparametrization of the Bradley-Terry model \citep{RB52a},
%The Bradley-Terry model is a popular paired comparison model. 
which asserts that for two players with strength 
parameters $\lambda_i$ and $\lambda_j$, the probability that $i$ wins is
$P(i \mbox{ beats } j)=\lambda_i/(\lambda_i+ \lambda_j)$.

\subsection{Glicko}
One restriction with the Elo system is the assumption of constant variance
across players. To address this problem, \cite{Glicko} proposed 
the Glicko system, which characterizes a player's by two numbers: the mean ($\mu$) to measure the average skill and
the variance ($\sigma^2$) to measure the degree of uncertainty in the player's skill.
To begin, it divides time into
several rating periods and assumes players’ skills are constant within each rating period.
Prior to rating period $t$, a player's skill ($\theta_{it}$) is assumed to follow $N(\mu_{it}, \sigma^2_{it})$. 
During the rating period, suppose that player $i$ plays $m_j$ games against opponent $j$, where $j=1,\ldots,J$,
and that the $j$th opponent's strength $\theta_j$ follows $N(\mu_{jt},\sigma_{jt}^2)$, with $\mu_{jt}$ and $\sigma_{jt}^2$ known.
Then, Glicko models the game outcomes by the Bradley-Terry model and updates skills 
by their posterior means and variances, calculated from some large sample approximations. 
Let $s_{ijl}$ be the outcome of the $l$th game where $i$ plays against opponent $j$,
with $s_{ijl}=1$ if $i$ wins, $s_{ijl}=0.5$ if the game results in a tie, 
and $s_{ijl}=0$ if $i$ loses.
The Glicko system is summarized as follows:
\begin{subequations}
\begin{align}
&\mu_{i,t+1} =
\mu_{it} + \frac{b}{\frac{1}{\sigma^2_{it}} +\frac{1}{\delta^2}}
\sum_{j=1}^J \sum_{l=1}^{m_j}
g(\sigma_{jt})(s_{ijl}- \hat{p}_{ij}),
\label{glicko-1}
\\
&\sigma^2_{i,t+1} =
\left(\frac{1}{\sigma^2_{it}} +\frac{1}{\delta_i^2}\right)^{-1} + \nu^2,
\label{glicko-2}
\end{align}
\end{subequations}
where $b=\log (10)/400$,
\begin{subequations}
\begin{align}
& g(\sigma)=\frac{1}{\sqrt{1+\frac{3b^2 \sigma^2}{\pi^2}}},
\label{g}
\\
& \hat{p}_{ij}=\frac{1}{1+ 10^{-g(\sigma_{jt})(\mu_{it}-\mu_{jt})/400}},
\label{p_ij}
\\
& \delta_i^2 = \left[b^2 \sum_{j=1}^J m_j (g(\sigma_{jt}))^2 \hat{p}_{ij} (1-\hat{p}_{ji})\right]^{-1},
\label{del}
\end{align}
\end{subequations}
and $\nu^2$ is a constant indicating the increase in the posterior variance from 
a rating period to the next rating period. 
The addition of $\nu^2$ is justified by assuming that strength $\theta_{it}$ 
evolves over time through a random walk model.
The value of $\nu^2$ needs to be inferred in the model fitting process.
The computations of \eqref{glicko-1} and \eqref{glicko-2} are performed simultaneously 
for all players during the rating period.  
%It is reported in \cite{Glicko} that the Glicko system performs best when
%the number of games per player is around 5-10 in a rating period. 
%For a detailed account of Glicko system, see \cite{Glicko}.

\subsection{Rating systems for multiple teams/players}
\label{MM}
Many online games involve multiple teams and players.
TrueSkill is the Bayesian ranking system developed by
Microsoft Research \citep{RH06a} for Xbox live.
It updates the skill ratings for players after each game.
See also \cite{TTT07} for an extension of TrueSkill for historical ratings
through time.
Suppose that there are $k$ teams in the current match,
with possibly multiple players in each team.
The current belief about a player's skill is assumed to follow a normal distribution with mean 
$\mu$ and variance $\sigma^2$, regarded as the prior of skill. 
Then, TrueSkill uses the Thurstone-Mosteller model for modeling game outcomes,
and applies approximate message passing techniques to revise the belief about a 
player' skill;
essentially, the revised strength is represented by the approximated posterior mean and 
variance.
Particularly, for a two-player game with
the winning player denoted by $W$ and the losing player by $L$,
their approximate Bayesian inference gives the following update equations for $\mu_W$, $\mu_L$,
$\sigma_W$ and $\sigma_L$:
\begin{align*}
\mu'_W &= \mu_W + \frac{\sigma_W^2}{c_{ij}}\cdot \upsilon \left( \frac{\mu_W - \mu_L}{c_{ij}}, \frac{\epsilon}{c_{ij}}\right) \,\, \mbox{and  }
&\sigma'_W &= \sigma_W \sqrt{1-\frac{\sigma^2_W}{c^2_{ij}} \cdot \omega\left(\frac{\mu_W - \mu_L}{c_{ij}},\frac{\epsilon}{c_{ij}} \right)}\\
\mu'_L &= \mu_L - \frac{\sigma_L^2}{c_{ij}}\cdot \upsilon \left( \frac{\mu_W - \mu_L}{c_{ij}}, \frac{\epsilon}{c_{ij}}\right)\,\, \mbox{and  }
&\sigma'_L &= \sigma_L \sqrt{1-\frac{\sigma^2_L}{c^2_{ij}} \cdot \omega\left(\frac{\mu_W - \mu_L}{c_{ij}},\frac{\epsilon}{c_{ij}} \right)} \, ,
\end{align*}
where $c^2_{ij} = 2 \beta^2 + \sigma_W^2 + \sigma_L^2$, 
the two functions $\upsilon$ and $\omega$ are given by
$$
\upsilon(t, \alpha) = \frac{\phi(t-\alpha)}{\Phi(t-\alpha)} \quad \mbox{and}
\quad \omega(t, \alpha) = \upsilon(t, \alpha)\cdot(\upsilon(t, \alpha) + (t-\alpha)),
$$
and $\epsilon$ is the draw margin determined by the chance of drawing.
The parameter $\beta$ in $c^2_{ij}$ represents the variance of performance; the notation $\phi$ and $\Phi$ refer to the density and cumulative distribution functions of a standard normal variate. 
Note that the Thurstone-Mosteller model uses a normal distribution, 
but the Bradley-Terry model is a logistic distribution. 

In related work, \cite{wenglin} employ the Woodroofe-Stein's identity and 
moment matching techniques to approximate the posterior mean and variance of a player's strength. 
%Let $\theta_{iq}$ denote the skill of the $q$th player of the $i$th team.
%Suppose that, prior to the game, $\theta_{iq}$ 
%is normally distributed with mean $\mu_{iq}$ and variance $\sigma^2_{iq}$. 
%Suppose further that the strength of the $i$th team is the sum of all its members; 
%that is, $\theta_i =\sum_{q=1}^{n_i} \theta_{iq}$.
Let the current belief about the $q$th player of the $i$th team be normally distributed 
with mean $\mu_{iq}$ and variance $\sigma^2_{iq}$.
Their update equations for $\mu_{iq}$ and $\sigma^2_{iq}$ are below:
\begin{align}
&\mu_{iq}' =
\mu_{iq} + \frac{\sigma_{iq}^2}{\sigma_i^2} \Omega_i,
\quad
(\sigma^2_{iq})' = \sigma^2_{iq} {\rm max}
\left(1- \frac{\sigma^2_{iq}}{\sigma^2_i} \Delta_i, \kappa \right),
\label{wl}
\end{align}
where $\sigma^2_i=\sum_{q=1}^{n_i} \sigma^2_{iq}$, 
the parameter $\kappa$ is a small positive lower bound to avoid a negative variance,
and the quantities $\Omega_i$ and $\Delta_i$ are defined as
\begin{align}
& \Omega_i = \sum_{j:j \neq i} \frac{\sigma_i^2}{c_{ij}} (s_{ij}-\hat{p}_{ij}),
\; \Delta_i = \gamma_i \sum_{j:j \neq i} \big(\frac{\sigma_i}{c_{ij}}\big)^2 \hat{p}_{ij} \hat{p}_{ji}.
\label{bg}
\end{align}
In \eqref{bg}, the summation is over all teams $j \neq i$,
$s_{ij}=1$ if $i$ beats $j$, 0.5 if a tie occurs, and 0 otherwise, and
$\hat{p}_{ij}$ is the estimated win probability of $i$ over $j$.
With the Bradley-Terry models, $\hat{p}_{ij}$ is given as
\begin{align}
\hat{p}_{ij}= \frac{e^{\mu_i/c_{ij}}}{e^{\mu_i/c_{ij}} + e^{\mu_j/c_{ij}}},
\mbox{ where } c_{ij}=(\sigma_i^2+\sigma_j^2+2 \beta^2)^{1/2}.
\label{piq}
\end{align}
The parameter $\gamma_i <1 $ in \eqref{bg} controls the reduction rate of variance, 
set to $1/k$ or $\sigma_i/c_{ij}$, where $k$ is the number of teams in the current match.
Note that if the scale parameter $1/c_{ij}$ in \eqref{piq} is replaced by $b=\log(10)/400$,
then $\hat{p}_{ij}$ is of the form \eqref{BT}.
%then $\hat{p}_{ij}=1/(1+e^{-b(\mu_{i}-\mu_{j})})$, which is also of the form \eqref{BT}.

\section{The two-stage rating method}
\subsection{Main framework} 
\label{2stage}
Weng and Lin's formula \eqref{wl} updates skills after each game,
and it concerns only inferences about individual skills.
The reason for their ignoring team skills might be that, 
for online games, 
partnerships are often provisional and hence team skills are of less interest.
Yet, for games such as doubles tennis, both team ranking and individual skills are of interest. 
In what follows we will extend Weng and Lin's method by allowing the team strength to be
a weighted sum of individual skills and the skill update to be performed after each
game or a rating period. 
Then, we formulate it as a general Bayesian two-stage rating method.
Lemma \ref{lem1} and Theorem \ref{thm1} below establish the main framework.

%Although the framework can be applied to multiple teams comparisons,
%here we will confine attention to paired comparison data.
%Since systems such as Glicko update skills after a rating period, here we 
%consider a rating period in which there are $m$ head-to-head games played by
%a total of $k$ distinct teams. 
%We will derive the update formulas after the completion of a rating period.
%Of course, for systems that rate players after each game such as Elo, 
%we just let the rating period
%to be consisting of a single head-to-head game played by 2 teams.

Let $D$ denote the game outcomes in an updating period and
$\theta_i$ be the strength of team $i$, $i=1,...,k$.
Here an updating period can be the completion of a tournament or just a single match,
and $k$ is the number of distinct teams during this period.
%We are to update players skill after an updating period. 
We may use the term rating period interchangeably.
In the Bayesian framework, the strength parameter $\theta_i$ is a random variable.
Prior to the rating period, $\theta_i$ is assumed to follow $N(\mu_i,\sigma_i^2)$.
This is the current belief about $i$.
Let $Z_i$ be the normalized quantity of $\theta_i$,
\begin{equation}
 Z_{i}=\frac{\theta_{i}-\mu_{i}}{\sigma_{i}},\;i=1,...,k.
  \label{zi}
\end{equation}
So, $Z_i$ is also a random variable and, prior to the rating period,
$Z_i$ follows $N(0,1)$. 
The posterior distribution of $(Z_1,...,Z_k)$ given game outcomes $D$ is
\begin{align}
&p(z_1,...,z_k|D) \propto (\prod_{i=1}^k \phi(z_i)) L(z_1,...,z_k; D),
\label{postZ}
\end{align}
where $\phi(\cdot)$ is the density function of a univariate standard normal variate, and
$L(z_1,...,z_k;D)$ is the likelihood function of $(z_1,...,z_k)$ based on game outcomes $D$.
Denote the posterior means of $\theta_i$ given $D$ and $Z_i$ given $D$ as
$E(\theta_i|D)$ and $E(Z_i|D)$, respectively; similarly, denote the posterior variances as
$Var(\theta_i|D)$ and $Var(Z_i|D)$. 
Define
\begin{align}
E_i =\sigma_i E(Z_i|D) \quad {\rm and} \quad 
V_i= 1- Var(Z_i|D).
\label{EV}
\end{align}

\begin{lemma}
The posterior mean and variance of team $i$'s strength $\theta_i$ given game outcomes
$D$ can be written as
\begin{subequations}
\begin{align}
& E(\theta_i|D)= \mu_i + E_i,
\label{lem1_ei}
\\
& Var(\theta_{i}|D)=\sigma_i^2(1-V_i).
\label{lem1_vi}
\end{align}
\end{subequations}
\label{lem1}
\end{lemma}
The proof follows easily from the relation between $Z_i$ and $\theta_i$ in \eqref{zi}.
First write
$\theta_i= \mu_i + \sigma_i Z_i$ by \eqref{zi}, 
next take posterior means and variances on
both sides, and then \eqref{lem1_ei} and \eqref{lem1_vi} follow.
Lemma \ref{lem1} says that the quantity $E_i$ is the expected amount of adjustment 
in team $i$'s mean strength $\mu_i$, 
and the quantity $V_i$ indicates the reduction factor in team $i$'s variance.
This forms the first stage of our framework.  The following lemma
establishes the bounds for the expected value of $V_i$ with respect to the
random game outcomes $D$.

\begin{lemma}
The expected value of $V_i$ lies between 0 and 1; that is,
$0 \leq E(V_i) \leq 1$.
\label{lem2}
\end{lemma}
{\bf Proof}. 
By \eqref{zi} we have $Var(Z_i)=1$; and together with the inequalities
$0 \leq E(Var(Z_i|D)) \leq Var(Z_i)$,
we obtain
\begin{align*}
1 =Var(Z_i) \geq E(Var(Z_i|D)) = E(1-V_i) = 1-E(V_i) \geq 0.
\end{align*}
Hence, $0 \leq E(V_i) \leq 0$. This completes the proof.

Lemma \ref{lem2} suggests that reasonable estimates of $V_i$ would lie between 0 and 1;
therefore, by \eqref{lem1_vi}, the resulting estimate of 
$Var(\theta_{i}|D)$ would be less than $\sigma_i^2$.
The interpretation is that as a team participates in more matches, we would learn more
about the team's strength, and hence the uncertainty about the
team's strength is expected to get smaller.

In Theorem \ref{thm1} below, we assume that a team's strength is a weighted sum of its members'
strengths; that is,	
$\theta_i= \sum_{q=1}^{n_i} \alpha_{iq}\theta_{iq}$, where
$\theta_{iq}$ is the strength of the $q$th player of team $i$, and $\alpha_{iq}$ is the weight representing the contribution of the player.
For example, for many online games, the amount of time team members spent on the game may differ, and stronger players may have larger contribution to the game; and for team sports consisting of a fixed number of players on the field, the contributions of team members from a large roster may be quite different. In fact, in TrueSkill2, players' play time are incorporated into the weights.	
With $\alpha_{iq} = 1$, it corresponds to summing up members' skills; 
and with $\alpha_{iq} = 1/n_i$, it gives the average strength.
Here the team sizes $n_i$ can be unequal.
Note that calling $\alpha_{ij}$ a weight is slightly misusing the terminology as the
values need not sum to 1.
Now, assume that at the start of the rating period,
the prior distribution of the strength parameter $\theta_{iq}$ is
$N(\mu_{iq},\sigma_{iq}^2)$ and $\theta_{iq}$'s are independent.
So, $\theta_i$ has a prior $N(\mu_i,\sigma_i^2)$ with
$\mu_i=\sum_{q=1}^{n_i}\alpha_{iq} \mu_{iq}$ and
$\sigma_i^2=\sum_{q=1}^{n_i} \alpha^2_{iq} \sigma^2_{iq}$.

\begin{theorem}
Suppose that each player joins just one team within an updating period.
Let $E_i$ and $V_i$ be as in \eqref{EV}.
Then, 
\begin{subequations}
\begin{align}
& E(\theta_{iq}|D)=\mu_{iq} + \frac{\alpha_{iq} \sigma^2_{iq}}{\sigma_i^2} E_i,
\label{ei}
\\
& Var(\theta_{iq}|D)= \sigma_{iq}^2 \left[1- \left(\frac{\alpha_{iq}\sigma_{iq}}{\sigma_i}\right)^2 V_i \right].
\label{vi}
\end{align}
\end{subequations}
\label{thm1}
\end{theorem}

The derivation of Theorem \ref{thm1} is based on the Woodroofe-Stein's identity.
The basic steps are below.
We first use this identity to express the mean and covariance of the posterior distributions
of the normalized team skills \eqref{postZ} in terms of the gradient and Hessian of 
the likelihood function $L$; 
and similarly for the mean and covariance of the posterior distributions of the
normalized individual skills. 
Then, from these expressions, we extract the relationship between team skills
and individual skills through differentiation rules.
A brief review of the identity is given in \ref{app0}, 
and the proof of Theorem \ref{thm1} is in \ref{app1}.
The proof resembles that in \cite{wenglin}, but here we extend their results in two ways.
First, we consider a team's strength as a weighted sum of individuals' strengths.
With the inclusion of weights, the normalized team skills are slightly different,
yet the differentiation technique is similar. 
Second, we allow the skill to be updated after a rating period.
If there are $m$ independent games during the rating period, then
the likelihood function $L$ in \eqref{postZ} is the product of $m$
individual likelihood terms. This likelihood can be compared with that in 
the multiple teams scenario in \cite{RH06a} and \cite{wenglin}. Specifically,
they consider a single game with multiple teams, a $k$-team game, say;
the outcome of a $k$-team game is considered 
as a result of $k-1$ or $k(k-1)/2$ two-team games, 
and the resulting likelihood of the $k$-team game is the product of several
individual two-team likelihoods. So, though the likelihoods and subsequent derivations
are alike, there is a subtle difference between them.
Theorem \ref{thm1} establishes the second stage of our framework.
Equation \eqref{ei} says that
the adjustment to player $q$'s mean strength $\mu_{iq}$ is proportional to 
$q$'s contribution $\alpha_{iq}$ and its uncertainty $\sigma_{iq}^2$.
The greater the contribution, the larger the adjustment;
the higher the uncertainty, the larger the adjustment.
Equation \eqref{vi} shows that the reduction factor for $\sigma_{iq}^2$ 
is proportional to $(\alpha_{iq} \sigma_{iq})^2$; 
the greater the contribution, the more we learn about $q$'s skill,
and hence the smaller the uncertainty about the $q$'s strength.
Now, suppose that there are $k$ teams in the updating period,
and let $\Omega_i$ and $\Delta_i$ denote estimates of $E_i$ and $V_i$ in \eqref{EV}.
Then, our two-stage update equations can be written as the following:

Team skill update:  for $i=1,...,k$,
\begin{subequations}
\begin{align}
&\mu_i' = \mu_i + \Omega_i,
\label{mu'}
\\
&(\sigma^2_i)' = \sigma^2_i(1- \Delta_i),
\label{sig'}
\end{align}
\end{subequations}

Individual skill update: for $q=1,...,n_i$,
\begin{subequations}
\begin{align}
&\mu_{iq}' =
\mu_{iq} + \frac{\alpha_{iq}\sigma_{iq}^2}{\sigma_i^2} \Omega_i,
\label{muij'}
\\
&(\sigma^2_{iq})' = \sigma^2_{iq}
\left(1- \frac{\alpha_{iq}\sigma^2_{iq}}{\sigma^2_i} \Delta_i \right).
\label{vij'}
\end{align}
\end{subequations}
This general framework is presented in Algorithm \ref{algo1}.
In particular, when $\alpha_{iq}=1$ for all $i$ and $q$,
the equations \eqref{muij'} and \eqref{vij'} simplify to formulas in \cite{wenglin}.
We make some remarks here. 
First, the two-stage framework presented here
actually holds for games with multiple teams in a match,
but in the rest of the paper we will focus on head-to-head games.
Section \ref{subsec:comb} shows how existing rating systems for
head-to-head games can be incorporated into the first stage of our framework.
Second, the assumption that each player joins just one team in the updating period is 
%useful for deriving the simple relationship between the individual
%and the team skills in \eqref{muij'} and \eqref{vij'};
satisfied for our applications in Section \ref{expt}.
Possible relaxation of the assumption will be discussed at the concluding section.
%if we are to update skills after each game, then an updating period consists
%of a single match, and surely a player joins just one team within this period. 

\subsection{Combining with two-player updating equations}
\label{subsec:comb}
The main task is to determine the estimates $\Omega_i$ and $\Delta_i$
in \eqref{mu'} and \eqref{sig'} when combined with different updating systems.

\subsubsection{Revisited Weng and Lin's method}
For paired comparisons, $\Omega_i$ and $\Delta_i$ in \eqref{bg} are 
reduced to the following: 
\begin{align}
& \Omega_i = \frac{\sigma_i^2}{c_{ij}} (s_{ij}-\hat{p}_{ij}) \quad {\rm and}
\quad \Delta_i = \gamma_i \hat{p}_{ij} \hat{p}_{ji} \big(\frac{\sigma_i}{c_{ij}}\big)^2,
\label{bg_2team}
\end{align}
where $\gamma_i$ is set to $1/2$ or $\sigma_i/c_{ij}$.
Now we will show that, for paired comparisons, 
$(\sigma^2_{iq}/\sigma^2_i)\Delta_i$ is always less than 1, and hence
the positive threshold $\kappa$ in
\eqref{wl} to prevent a negative variance is actually not necessary.
%$1-(\sigma^2_{iq}/\sigma^2_i)\Delta_i$ is positive; or equivalently,
To see this, 
%from \eqref{bg} that $\Delta_{i} = \gamma_{j}(\sigma_{i}/c_{ij})^{2}\hat{p}_{ij}\hat{p}_{ji}$ 
by the expression of $\Delta_i$ in \eqref{bg_2team} and the definition of $c_{ij}$ in \eqref{piq}, 
we obtain
\begin{align*}
\frac{\sigma_{iq}^{2}}{\sigma_{i}^{2}}\Delta_{i} 
&=
\gamma_j \frac{\sigma_{iq}^{2}}{\sigma_{i}^{2}} \frac{\sigma_{i}^2}{c_{ij}^2}\hat{p}_{ij}\hat{p}_{ji}
= \gamma_{j} \hat{p}_{ij}\hat{p}_{ji} \left(\frac{\sigma^{2}_{iq}}{\sigma^{2}_{i} + \sigma^{2}_{j} + 2\beta^{2}}\right),
\end{align*}
which is less than 1
as $0 < \gamma_{j}, \hat{p}_{ij}, \hat{p}_{ji} < 1$ and $\sigma^{2}_{iq} \leq \sigma^{2}_{i}$.
So, the update equations \eqref{mu'}, \eqref{sig'}, \eqref{muij'}, and \eqref{vij'} 
can be applied with $\Omega_i$ and $\Delta_i$ given in \eqref{bg_2team}. 

\begin{algorithm}
\caption{Framework of our two-stage rating method}
\label{algo1}
\begin{enumerate}
\item Given a game outcome and current $\mu_{iq}$ and $\sigma^2_{iq}$, $i=1,...,k$,
$q=1, ..., n_i$, where $k$ is the number of distinct teams in the updating period.
\item For $i=1,...,k$, set
$\mu_i = \sum^{n_i}_{q=1}\alpha_{iq}\mu_{iq},\; 
\sigma^2_i = \sum^{n_i}_{q=1} \alpha_{iq}^2 \sigma^2_{iq}$.
%set $s_{i=1$ if $i$ wins, and 0 if $i$ loses.
\item \label{item:csq} For $i=1,...,k$, calculate $\Omega_i$ and $\Delta_i$ by existing rating system.
\item 
\begin{enumerate}
\item \label{item:i_loop} (first stage) Team skill update: 
For $i =1,2$, 
%calculate
%\begin{align}
%\hat{p}_{i} = \frac{e^{\mu_i/c}}{e^{\mu_1/c} + e^{\mu_2/c}},\;
%\Omega_i = \frac{\sigma^2_i}{c}(s_i-\hat{p}_{i}),\; 
%\Delta_i = \gamma (\frac{\sigma_i}{c})^2 \hat{p}_{1} \hat{p}_{2},
%\label{OD}
%\end{align}
let
\begin{align*}
&\mu_i' = \mu_i + \Omega_i,\;\;(\sigma^2_i)' = \sigma^2_i(1- \Delta_i).
\end{align*}
\item (second stage) Individual skill update: 
For $q = 1, ... ,n_i$, let
\begin{align}
&\mu_{iq}' = \mu_{iq} + \frac{\alpha_{iq} \sigma^2_{iq}}{\sigma^2_i}\Omega_i,\;\; 
(\sigma^2_{iq})' = \sigma^2_{iq} \left[1- \left(\frac{\alpha_{iq} \sigma_{iq}}{\sigma_i}\right)^2 \Delta_i
\right].
\label{ind}
\end{align}
\end{enumerate}
\end{enumerate}
\end{algorithm}

\begin{algorithm}
	\caption{The two-stage-Elo (head-to-head games with possibly uneven team sizes)}
\label{algoEloD}
\begin{enumerate}
\item Given $K>0$, a game outcome between 1 and 2, and current $\mu_{iq}$, $i=1,2$, $q=1,...,n_i$.
\item For $i=1,2$, set
$\mu_i = \sum^{n_i}_{q=1}\alpha_{iq}\mu_{iq}$,\;
%\sigma^2_i = \sum^{2}_{q=1} \alpha_{iq}^2 \sigma^2_{iq}$;\\
and set $s_{ij}=1$ if $i$ wins, 1/2 if a draw occurs, and 0 if $i$ loses.
\item For $i=1,2$, set $\Omega_i=K(s_{ij}-\hat{p}_{ij})$, where
\begin{align}
& \hat{p}_{ij} = \frac{1}{1+e^{-b(\mu_i -\mu_j)}}.
\label{pi_EloD}
\end{align}
\item
\begin{enumerate}
\item (first stage) Team skill update: 
For $i =1,2$, 
let
\begin{align*}
&\mu_i' = \mu_i + \Omega_i,
\end{align*}
\item (second stage) Individual skill update: 
For $q = 1,...,n_i$, let
\begin{align}
&\mu_{iq}' = \mu_{iq} + \frac{\alpha_{iq}}{\sum_{q=1}^{n_i} \alpha_{iq}^2}\Omega_i.
\label{eloDmu}
\end{align}
\end{enumerate}
\end{enumerate}
\end{algorithm}

\begin{algorithm}
	\caption{The two-stage-Glicko (head-to-head games with possibly uneven team sizes)}
\label{algoGlickoD}
\begin{enumerate}
\item Given game outcomes in a rating period and current ratings at team level, $\mu_{i}$ and $\sigma^2_{i}$, $i=1,...,k$,
where $\mu_i = \sum^{n_i}_{q=1} \alpha_{iq}\mu_{iq}$, $\sigma^2_i = \sum^{n_i}_{q=1}\alpha_{iq}^2\sigma^2_{iq}$,
and $k$ is the number of teams in the updating period.
\item Set $b=\log 10/400$; set $g(\sigma)$, $\hat{p}_{ij}$, and $\delta_i^2$ as in \eqref{g}-\eqref{del}. Define
$$\Omega_i = \frac{b}{\frac{1}{\sigma^2_{i}} +\frac{1}{\delta_i^2}}
\sum_{j=1}^J \sum_{l=1}^{m_j}
g(\sigma_{j})(s_{ijl}- \hat{p}_{ij}),$$
$$\Delta_i= \frac{\sigma_i^2}{\sigma_i^2 + \delta_i^2}.$$
\item
\begin{enumerate}
\item (first stage) Team skill update: 
For $i =1,...,k$, let
\begin{align*}
&\mu_i' = \mu_i + \Omega_i,\;\;(\sigma^2_i)' = \sigma^2_i(1- \Delta_i).
\end{align*}
\item (second stage) Individual skill update: 
For $q = 1,...,n_i$, let
\begin{align*}
&\mu_{iq}' = \mu_{iq} + \frac{\alpha_{iq}\sigma^2_{iq}}{\sigma^2_i}\Omega_i,\;\; 
(\sigma^2_{iq})' = \sigma^2_{iq} \left(1-\frac{\alpha_{iq}^2\sigma^2_{iq}}{\sigma^2_i}\Delta_i\right) + \nu^2.
\end{align*}
\end{enumerate}
\end{enumerate}
\end{algorithm}

\subsubsection{Combining with Elo}
\label{subsecEloD}
The Elo system \eqref{elo} is of the form \eqref{mu'} with 
$\Omega_i=K(s_{ij}-\hat{p}_{ij})$.
%when updating after each match,
%and $\Omega_i=K \sum (s_{ij}-\hat{p}_{ij})$ when updating after a rating period,
%where the summation is over all games team $i$ plays.
With its assumption of equal variance, 
we have $\sigma_{iq}=\sigma$ $\forall i,q$, and hence
\begin{align*}
& \frac{\alpha_{iq} \sigma_{iq}^2}{\sigma_i^2} =
\frac{\alpha_{iq} \sigma^2}{\sum_{q=1}^{n_i} \alpha_{iq}^2 \sigma^2}
=\frac{\alpha_{iq}}{\sum_{q=1}^{n_i} \alpha_{iq}^2}.
\end{align*}
Letting the current strength be $\mu_{iq}$,
the mean update equation in \eqref{ind} becomes
\begin{align*} 
& \mu_{iq}' = \mu_{iq} + \frac{\alpha_{iq}}{\sum_{q=1}^{n_i} \alpha_{iq}^2} \Omega_i.
\end{align*}
For the sum-up approach and the average approach, we have
\begin{align} 
& \mu_{iq}' = \mu_{iq} + \frac{1}{n_i} \Omega_i
\quad {\rm and} \quad
\mu_{iq}' = \mu_{iq} + \Omega_i,
\label{elo_iq'}
\end{align}
respectively. We present the two-stage Elo in Algorithm \ref{algoEloD}. 

In particular, if $n_1=n_2=2$, we obtain an Elo algorithm
for doubles, hereafter referred to as Elo-d.
Further, the sum-up approach gives $\alpha_{iq}=1$ for $i,q=1,2$,
and the team and individual updates become
\begin{equation}
\mu_i' = \mu_i+ \Omega_i, \quad
\mu_{iq}' = \mu_{iq} + \frac{1}{2}\Omega_i;
\label{elosum}
\end{equation}
and alternatively, the average approach sets $\alpha_{iq}=1/2$ for $i,q=1,2$, 
and we have
\begin{equation}
\mu_i' = \mu_i + \Omega_i, \quad
\mu_{iq}' = \mu_{iq} + \Omega_i.
\label{eloave}
\end{equation}
We note that though Elo is not a Bayesian rating system, its update
equation can be derived from a Bayesian framework.
For instance, the team skill update \eqref{mu'} with 
$\Omega_i=(\sigma_i^2/c_{ij}) (s_{ij}-\hat{p}_{ij})$ in \eqref{bg_2team} resembles
the Elo equation provided $\sigma_i=\sigma$ for all $i$; 
see also \cite{ing21} for deriving an Elo-like equation from a Bayesian perspective.
This justifies the incorporation of Elo into our Bayesian framework.

\subsubsection{Combining with Glicko}
%The Glicko system updates skills after a rating period. 
%Assume that each player joins just one team during this rating period.
It is easily seen that Glicko's update equation for mean skill \eqref{glicko-1}
is of the form \eqref{mu'} with
\begin{align*}
\Omega_{i,t}&=\frac{b}{\frac{1}{\sigma^2_{it}} +\frac{1}{\delta_i^2}}
\sum_{j=1}^J \sum_{l=1}^{m_j}
g(\sigma_{jt})(s_{ijl}- \hat{p}_{ij}).
\end{align*}
Though the variance update formula \eqref{glicko-2}
does not seem to be of the form \eqref{sig'}, we actually can rewrite it as
\begin{align}
\sigma^2_{i,t+1} 
= \left( \frac{1}{\sigma_{it}^2} + \frac{1}{\delta_i^2}\right)^{-1} + \nu^2
= \frac{\sigma_{it}^2 \delta_i^2}{\sigma_{it}^2 + \delta_i^2} + \nu^2
= \sigma^2_{it} \left(1-\frac{\sigma^2_{it}}{\sigma^2_{it} +\delta_i^2}\right) + \nu^2.
\label{glicko-v}
\end{align}
If without the addition of $\nu^2$, then \eqref{glicko-v} fits into the form \eqref{sig'}
with 
\begin{align*}
\Delta_i=\sigma^2_{it}/(\sigma^2_{it} +\delta_i^2). 
\end{align*}
As the variance addition $\nu^2$ can be justified as the evolution of player's
strength over time, we may include $\nu^2$ at the individual skill update stage.
The incorporation of Glicko into the two-stage method is presented in
Algorithm \ref{algoGlickoD}. In particular, for doubles matches
we have $n_1=n_2=2$ and will refer to it as Glicko-d.

\subsubsection{Combining with TrueSkill and others}
The update equations of True{S}kill for two-player games are given in Section \ref{MM}.
To incorporate the equations with our two-stage method, we simply substitute $\Omega_i$
and $\Delta_i$ in \eqref{mu'} and \eqref{sig'} with
\begin{align*}
\Omega_W &= \frac{\sigma_W^2}{c_{ij}}\cdot \upsilon \left( \frac{\mu_W - \mu_W}{c_{ij}}, \frac{\epsilon}{c_{ij}}\right) \quad {\rm and} \quad
\Delta_W = \frac{\sigma^2_W}{c^2_{ij}} \cdot \omega\left(\frac{\mu_W - \mu_L}{c_{ij}},\frac{\epsilon}{c_{ij}} \right),\\
\Omega_L &= -\frac{\sigma_L^2}{c_{ij}}\cdot \upsilon \left( \frac{\mu_W - \mu_W}{c_{ij}}, \frac{\epsilon}{c_{ij}}\right) \quad {\rm and} \quad
\Delta_L = \frac{\sigma^2_L}{c^2_{ij}} \cdot \omega\left(\frac{\mu_W - \mu_L}{c_{ij}},\frac{\epsilon}{c_{ij}} \right).
\end{align*}

%For True{S}kill with multiple teams, there are no analytical update form.
Since \eqref{ei} and \eqref{vi} in Theorem \ref{thm1} depend on the two-player rating 
system used in the first stage only through $E_i$ and $V_i$,
our method can be naturally incorporated with many other systems including
the Stephenson system, the algorithm by \cite{ing21}, some extensions of
Elo and Glicko that include covariates such as home field in the model, and so on.
The only requirement is that a team's strength is defined as the weighted sum of
individual strengths.
We may even combine our two-stage method with rating systems which can only be 
computed numerically, but without analytical updating equations.
To see how, suppose that there are $k$ teams in the current match, and that through numerical
computation the team skills are found to be $\mu'_i$ and $(\sigma'_i)^2$, for $i=1,...,k$. 
Then, by re-expressing $\mu'_i$ and $(\sigma'_i)^2$ as
\begin{align*}
\mu'_i = \mu_i + (\mu'_i - \mu_i) \quad {\rm and} \quad
(\sigma'_i)^2 = \sigma^2_i \left[1- \left(1-\frac{(\sigma'_i)^2}{\sigma^2_i}\right)\right],
\end{align*}
the team skill adjustments $\Omega_i$ and $\Delta_i$ can be calculated by
\begin{align*}
\Omega_i &= \mu'_i - \mu_i \quad {\rm and} \quad \Delta_i=1-\frac{(\sigma'_i)^2}{\sigma^2_i}.
\end{align*}
With $\Omega_i$ and $\Delta_i$, we can then update individual skills using \eqref{muij'} and \eqref{vij'}.

\subsection{Some equivalent properties}
For games with a fixed team size, for instance, doubles tennis, basketball, and so on,
the information contained in
the average strength and the total strength is the same, as they differ only by a scale.
Let $\hat{p}_{ij}^{\rm ave}$ and $\hat{p}_{ij}^{\rm sum}$ denote the estimated win 
probability of team $i$ over team $j$ using the average and the sum-up approaches, respectively.
Proposition \ref{prop1} below shows that, for the two-stage-Elo in
Algorithm \ref{algoEloD}, the estimated win probabilities 
$\hat{p}_{ij}^{\rm ave}$ and $\hat{p}_{ij}^{\rm sum}$ are the same.
% and so are the predictions. 
The key observation is that Elo's estimated win probability \eqref{pi_EloD} depends on
strengths only through the strength difference between the two competing teams.
So, it suffices to show that the strength differences by the
two approaches are the same when the team size is fixed. 
The proof is given in \ref{app2}.

\begin{proposition}
Suppose that $n_1=n_2=n$ for each match. 
Let $\hat{p}_{ij}^{\rm ave}$ and $\hat{p}_{ij}^{\rm sum}$ denote the estimated win probability of team $i$
over team $j$ using the average and the sum-up approaches, respectively.
Then, Algorithm \ref{algoEloD} yields
$\hat{p}_{ij}^{\rm ave}=\hat{p}_{ij}^{\rm sum}$ throughout the update process.
\label{prop1}
\end{proposition}

Proposition \ref{prop2} below shows that the estimated win probabilities 
$\hat{p}_{ij}^{\rm ave}$ and $\hat{p}_{ij}^{\rm sum}$ are the same
for the two-stage-Glicko in Algorithm \ref{algoGlickoD}.
The key observation is that Glicko's estimated win probability \eqref{p_ij} depends on
strengths only through the strength difference between the two competing teams and
the team variances.
The proof is given in \ref{app3}.

\begin{proposition}
Suppose that $n_1=n_2=n$ for each match. Let $\hat{p}_{ij}^{\rm ave}$ and $\hat{p}_{ij}^{\rm sum}$ denote the estimated win probability of team $i$
over team $j$ using the average and the sum-up approaches, respectively.
In Algorithm \ref{algoGlickoD}, if we set 
$\nu^{\rm ave} = n \nu^{\rm sum}$ and
initial standard deviations $\sigma_{iq}^{\rm ave} = n \sigma_{iq}^{\rm sum}$, 
then $\hat{p}_{ij}^{\rm ave}=\hat{p}_{ij}^{\rm sum}$ throughout the update process.
\label{prop2}
\end{proposition}

With these two propositions, experiments on doubles matches data in 
Section \ref{subsec:double} will just use the average approach.
Though propositions here consider only the two-stage-Elo and the two-stage-Glicko,
it is possible to apply similar arguments to other rating systems.

\section{Experiments}
\label{expt}
\subsection{Data from Halo 2}
We consider Small Teams and Large Teams data from Bungie Studios during the beta testing 
of the Xbox title Halo 2.\footnote{Credits for the use of the Halo 2 Beta Data set 
are given to Microsoft Research Ltd. and Bungie.} 
%We will use this data to illustrate the proposed two-stage method
%in Algorithm \ref{algo1}, with $\alpha_{ij}=1$ and $\alpha_{ij}=1/n_i$ in \eqref{ind}, 
%corresponding to summing up the strengths and averaging the strengths, respectively.
The Small Teams data consists of 27,539 game outcomes from 4992 players;
each game contains up to 12 players in 2 teams. 
The team size varies from team to team, and from game to game.
For instance, in game 1, there are 4 members in team 1 and 3 members in team 2; 
in game 2, there are 2 members in team 1 and just one member in team 2.
In each game, the individual members' scores are recorded.
The Large Teams data consists of 1199 games from 2576 players;
each game contains up to 16 players in 2 teams. 
These data have been analyzed by \cite{RH06a} and \cite{wenglin},
where the team score is determined as the sum of individual members' scores
and the team strength is defined as the sum of individual members' strengths; that is,
\begin{align}
\mbox{score}_i &=\sum_{q=1}^{n_i} \mbox{score}_{iq},\;i=1,2,
\label{s}
\\
\mu_i &=\sum_{q=1}^{n_i} \mu_{iq},\;i=1,2.
\label{sum_mu}
\end{align}
There are two concerns here. First,
with the team score defined as \eqref{s}, a larger team is more likely to
have a higher team score, and hence a higher win chance. 
%This is confirmed from data analysis. We found that, 
Indeed, after removing tie games, 
there are 4910 games with uneven number of players, where
larger teams won 3601 out of these 4910 games.
Second, with the team strength defined as the total strength as in \eqref{sum_mu},
a larger team would tend to have a greater strength, and hence a paired comparison
model like Bradley-terry model would assign a higher win probability to it.
Consequently, a team with more members has a higher win chance and tends to be
predicted as a winning team.
So, we also consider defining the team score as average score and the team strength
as the average strength; that is,
\begin{align}
\mbox{score}_i &=\sum_{q=1}^{n_i} \mbox{score}_{iq}/n_i,\;i=1,2,
\label{a}
\\
\mu_i &=\sum_{q=1}^{n_i} \mu_{iq}/n_i,\;i=1,2,
\label{ave_mu}
\end{align}

\subsubsection{Parameter settings and evaluation criterion}
We assess prediction performance of Algorithm \ref{algo1}
with $\Omega_i$ and $\Delta_i$ as in \eqref{bg_2team}. 
As in \cite{RH06a} and \cite{wenglin}, we set $\mu_i=25$ and $\sigma_i^2=(25/3)^2$ 
as initial values, and set the variance of performance $\beta^2=(25/6)^2$.
We set $\gamma_i$ in \eqref{bg} to $1/k$, where $k$ is the number of teams
in a game. For Small Teams data, we have $k$=2.
Following the evaluation criterion in these two papers,
we use the current $\mu$ to calculate $\hat{p}_{ij}$ and predict
the outcome of the next game, with tie games (score$_1$=score$_2$) 
excluded from the evaluation.
Further, if prior to the game we have $\mu_1 = \mu_2$, 
it is considered a wrong prediction.
This situation occurs in early games because
all players' $\mu$ were set equally in the beginning.
%The prediction error rate is the fraction of total matches
%(from the second to the last game) that are wrongly predicted.

To examine whether the improvement in prediction accuracy is significant, we conduct the McNemar test for dependent proportions. 
Let $\pi_i$, $i=1,2$, be the probability of correct prediction
with classifier $i$;
and let $m_{ij}$ be the number of cases for which classifier $i$ 
predicts correctly and classifier $j$ predicts incorrectly.
Then, the McNemar test statistic for $H_0: \pi_1 \geq \pi_2$ vs 
$H_1: \pi_1 < \pi_2$ is
$Z= (m_{21}-m_{12})/\sqrt{m_{12}+m_{21}}$,
and $H_0$ is rejected if $Z > z_{\alpha}$,
where $z_{\alpha}$ is the upper
$\alpha$ quantile of the standard normal distribution;
see \citet[Chapter 10]{agresti02}.
In our experiment, we will test whether the accuracy rate of the average strength approach ($\pi_2$) is greater than that of the sum of strength approach ($\pi_2$) on games not won by larger teams. The $p$-value will be reported.

\subsubsection{Results}
\label{halo_result}
Table \ref{tab:halo}(a) contains results with Small Teams data. The left hand side 
shows that, when team score is defined as the
sum of individual scores as in \eqref{s},
there are 21,251 games left after removing tie games.
Among these 21,251 games, 3601 are won by larger teams, 1309 are won by smaller teams, and the remaining games are of even team size.
So, out of the 4910 (=3601+1309) unbalanced matches, the win rate of larger teams
is 3601/4910 $\approx$ 73.34\%, disproportionately one-sided.
Then, as for the definition of team strength in step 2 of Algorithm \ref{algo1}, we consider both
the average approach and the sum of strengths approach, 
which correspond to setting $\mu_i$ as \eqref{sum_mu} and \eqref{ave_mu}, respectively.
For a total of 21,251 games, 
the sum of strengths approach correctly predicted 14,058 matches, which gives
an accuracy rate of 0.6616, equivalent to an
error rate of 0.3384 reported in Table 3 of \cite{wenglin};
and with the average strength approach, 
there are 13,263 correctly predicted games,
corresponding to an accuracy rate of 0.6241.
%The row ``sum-up'' indicates the sum-up approach, and the row ``average'' is the average approach.
%The column ``total'' is the number of games left after removing tie games;
%the column ``correct (acc)'' indicates the correctly predicted games with
%the associated accuracy rate in parenthesis.
%The column ``unequal-sized'' represents the number of games with unequal team sizes
%(i.e. $n_1 \neq n_2$);
%and the next two columns indicate the number of unequal-sized games for which 
%the larger team won, and the number of unequal-sized games which are correctly predicted. 
Among the 3601 games won by larger teams, the sum of strengths approach has correctly 
predicted 3531 games, about 98\% (found by 3531/3601) accuracy,
while the average strength approach only has 1979 correct predictions,
about 55\% (found by 1979/3601) accuracy.
% see output from python3 halo_sumScore.py
Yet for the 1309 games won by smaller teams, 
the sum of strengths approach has only 146 correct predictions, about
11\% accuracy (found by 146/1309), 
which is much less than the 71\% accuracy (found by 931/1309)
by the average strength approach; here the $p$-value of the McNemar test is nearly 0,
%of order $10^{-8}$ or smaller,
indicating a considerable difference between the average approach
and the sum of strengths approach.

The right hand side of Table \ref{tab:halo}(a) presents results with
the scenario where team score is set to 
the average score, as defined in \eqref{a}.
With this definition, there are 21,893 games left after removing tie games.
Among them, 3263 games are won by larger teams, 2290 are won by smaller teams,
and the remaining are of even size.
With the use of average score, of the 5553 (=3263+2290) unbalanced games, 
the win proportion of larger teams is about 58.76\% (found by 3263/5553), 
much closer to
a 50\% win rate.
The prediction results show that the sum of strengths approach 
has about 97\% prediction accuracy for games won by larger teams, but only 
about 11\% for games won by smaller teams.
In contrast, the average approach has accuracy rates 56\% and 67\%, respectively, 
which is much stable. 
The $p$-value of the McNemar test is also nearly 0.

The prediction results for Large Teams data are given in Table \ref{tab:halo}(b).
Compared with Small Teams data, here the sum of strengths approach has even poorer prediction performance for games won by smaller teams; 
the accuracy rate is around 7\% when team score is defined as the sum of scores, 
and around 5\% when team score is defined as the average score. 
The explanation of the poorer performance is that the team size can be even more unbalanced
in Large Teams data; hence, with the sum of strengths approach,
the gap between the team strengths will be wider and
the smaller team can hardly be predicted as the winner.
For both sides of Table \ref{tab:halo}(b), the $p$-values of the McNemar tests 
are also nearly 0.
%of order $10^{-8}$ or smaller,

%We also apply the two-stage-Elo described in Algorithm \ref{algoEloD} on this dataset.
%The prediction error rates with Elo's $K$ ranging from 20 to 110 are 
%presented in Figure \ref{fig:halo},
%where the solid line represents the sum of strengths approach %($\alpha_{ij}=1$) 
%and the dashed line represents the average strength approach. %($\alpha_{ij}=1/n_i$)
%The left plot shows that the sum of strengths approach consistently yields 
%smaller errors across all these $K$ values when the team score is defined as 
%the sum of individual scores, 
%while the right plot shows that the average strength approach performs better 
%when the team score is determined as the average of individual scores.
%This agrees with results in Table \ref{tab:halo}.

\begin{table}  \footnotesize
\caption{Prediction results for Halo2 games.}
\smallskip
% see 
% accRate_ave.txt & accRate_sum.txt Hua1/code/halo_smallteam_aScore%
% accRate_ave.txt & accRate_sum.txt Hua1/code/halo_smallteam_sScore%
% accRate_ave.txt & accRate_sum.txt Hua1/code/halo_largeteam_aScore%
% accRate_ave.txt & accRate_sum.txt Hua1/code/halo_largeteam_sScore%
% (generated by the commands: 
% python3 halo2.py smallteam.txt a
% python3 halo2.py smallteam.txt s
% python3 halo2.py largeteam.txt s
% python3 halo2.py largeteam.txt a
% McNemar_halo.R
\centering
\begin{tabular}{rrrrrrrrrrr}
              & games    & larger-win & smaller-win &&& games    & larger-win & smaller-win\\
              & 21,250   & 3601 & 1309 &&& 21,893 & 3263 & 2290\\
&&&&&&&&\\
team strength &  \multicolumn{3}{c}{correct predictions} &&&  \multicolumn{3}{c}{correct predictions}\\
sum-up        & 14,058 & 3531 & 146 &&& 13,740 & 3174 & 252\\
	&	(0.6616) & (0.9806) & (0.1115) &&& (0.6276) & (0.9727) & (0.1100) \\
average       & 13,263 & 1979 & 931 &&& 13768  & 1832 & 1533\\
	&	(0.6241) & (0.5496) & (0.7112) &&& (0.6289) & (0.5614) & (0.6694)
\end{tabular}\\
%\begin{tabular}{lrrrrrr}
% & total & correct (acc) & & unequal-size & larger-win & correct1\\
%sum-up & 21,250 & 14,058 (0.6616) & & 4910 & 3601 & 3531\\
%average & 21,250 & 13,263  (0.6241) & & 4910 & 3601 & 1979
%\end{tabular}\\
\smallskip
(a) Small Teams data.\\
Left: team score = sum of individual scores;
Right: team score = average of individual scores.\\
\bigskip
\centering
\begin{tabular}{rrrrrrrrrrr}
              & games    & larger-win & smaller-win &&& games    & larger-win & smaller-win\\
              & 823 & 216 & 112 &&& 878 & 207 & 176\\
&&&&&&&\\
team strength &  \multicolumn{3}{c}{correct predictions} &&&  \multicolumn{3}{c}{correct predictions}\\
sum-up        & 516  & 214 & 8 &&& 502  & 205 & 9\\
	&	(0.6270) & (0.9907) & (0.0714) &&& (0.5718) & (0.9903) & (0.0511)\\
average       & 472  & 111 & 69 &&& 492 & 100 & 106\\
&	(0.5735) & (0.5139) & (0.6161) &&& (0.5604) & (0.4831) & (0.6023)
\end{tabular}\\
%\begin{tabular}{lrrrrrr}
% & total & correct (acc) & & unequal-size & larger-win & correct1\\
%sum-up & 21,893 & 13,740 (0.6276) & & 5553 & 3263 & 3174\\
%average & 21,893 & 13,768 (0.6289) & & 5553 & 3263 & 1832
%\end{tabular}\\
\smallskip
(b) Large Teams data.\\
Left: team score = sum of individual scores;
Right: team score = average of individual scores.
\label{tab:halo}
\end{table}

\begin{figure}
\centering
% "cali...png" here are generated by 
% python3 calibration_halo.py
\begin{tabular}{cc}
  \includegraphics[width=.43\linewidth,height=5cm]{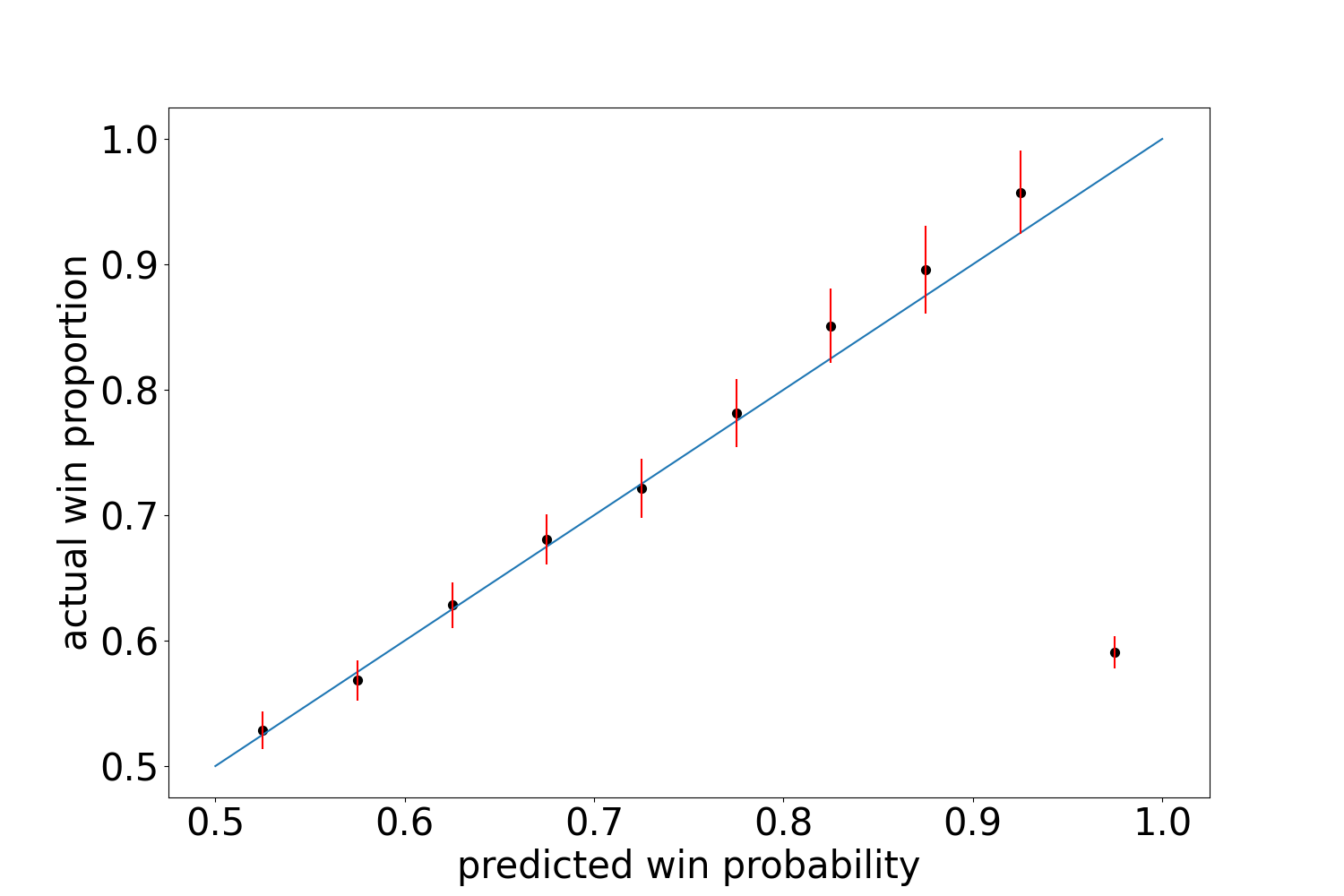} &
  \includegraphics[width=.43\linewidth,height=5cm]{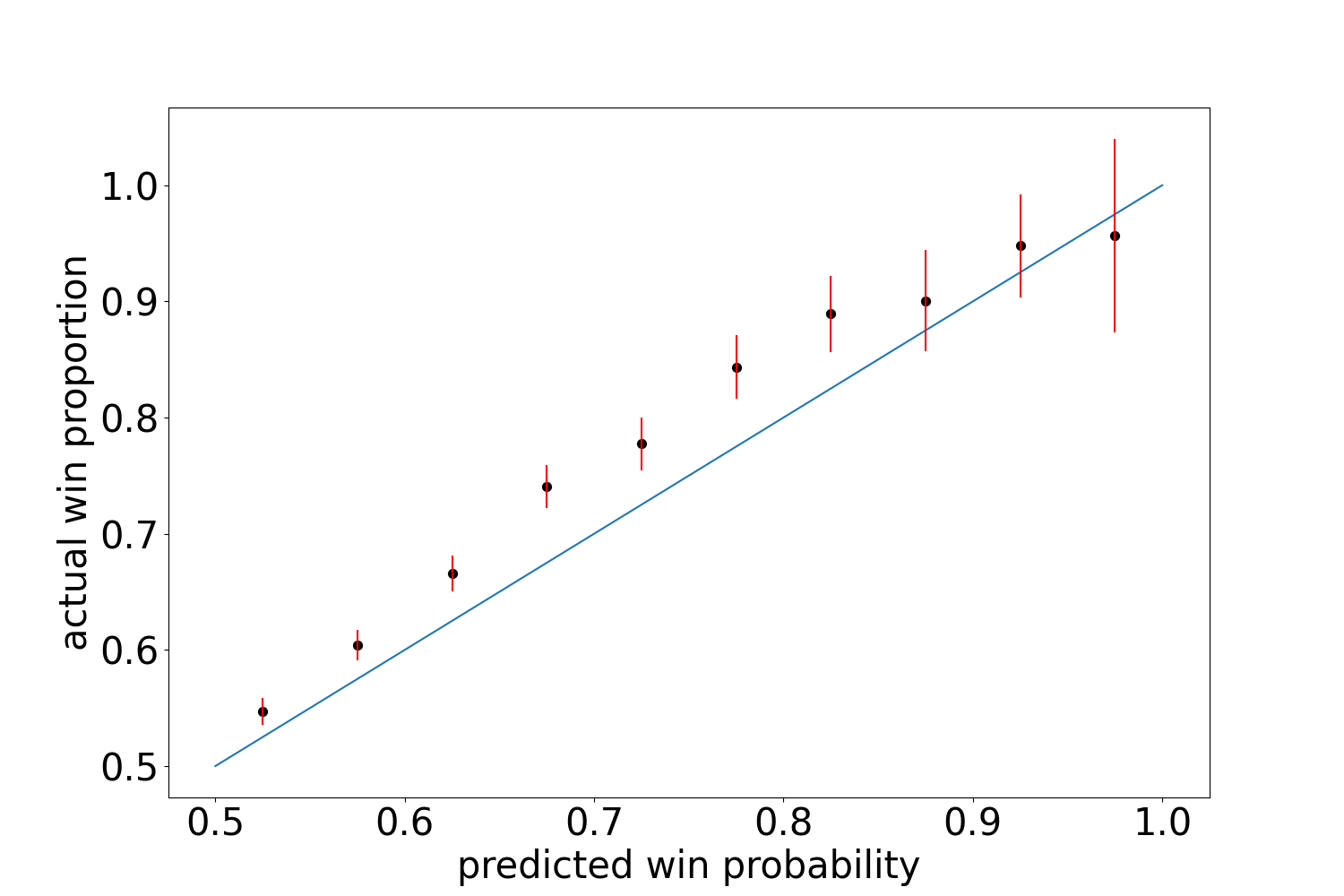} \\
\end{tabular}\\
\smallskip
(a) Small Teams data with average score.\\
Left: sum of strengths; Right: average strength\\
\smallskip
\centering
\begin{tabular}{cc}
  \includegraphics[width=.43\linewidth,height=5cm]{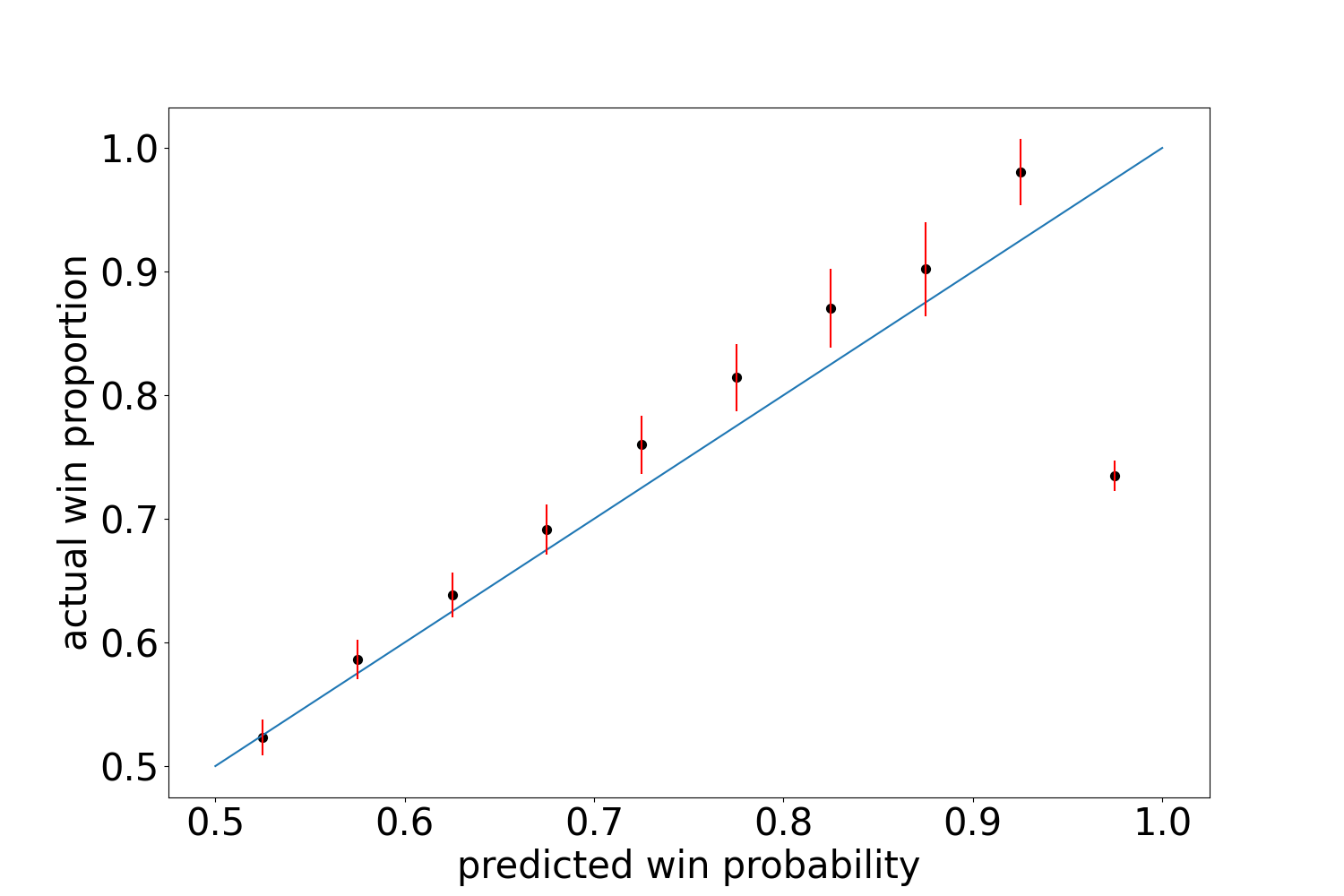} &
  \includegraphics[width=.43\linewidth,height=5cm]{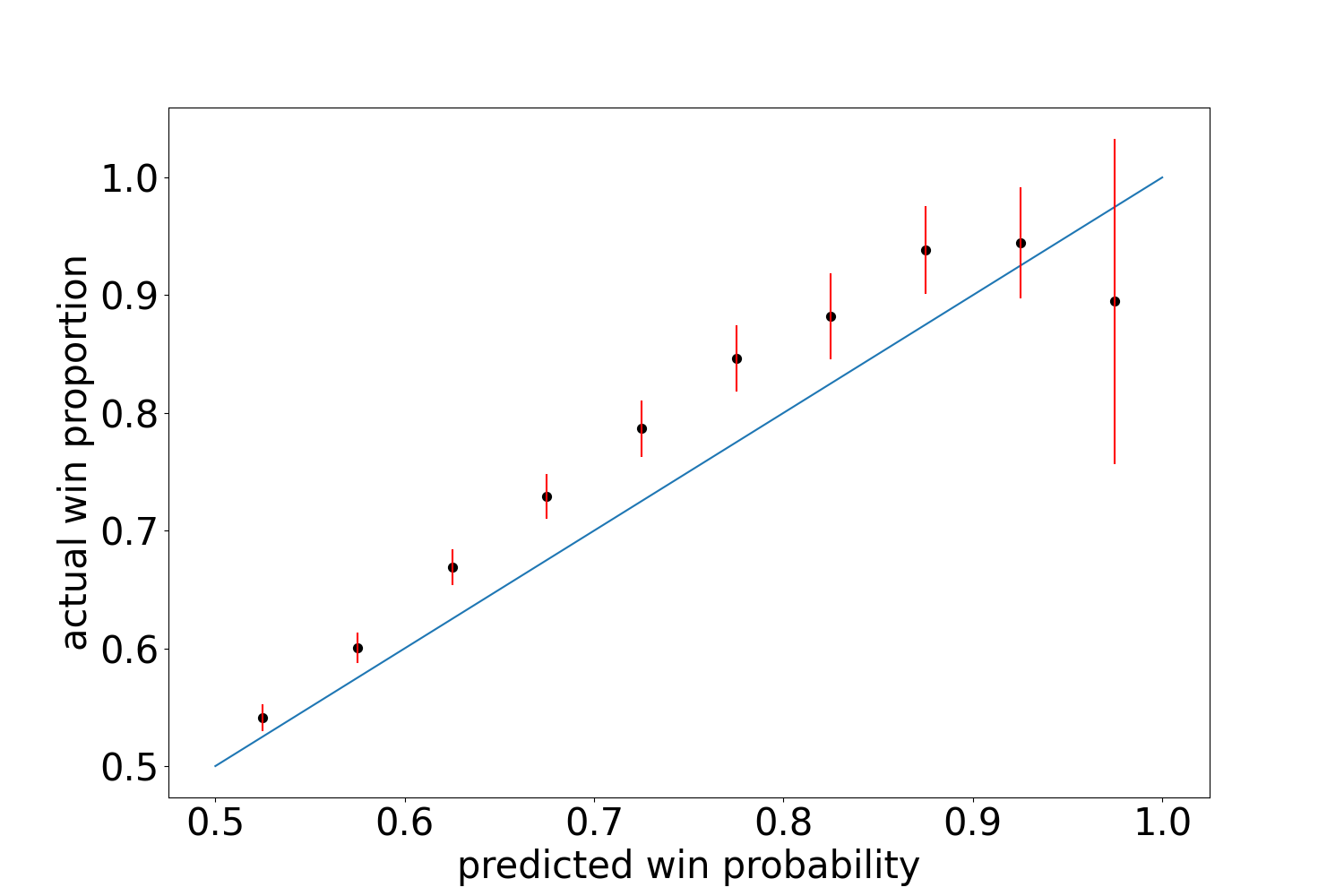} \\
\end{tabular}\\
\smallskip
(b) Small Teams data with sum-up score.\\ 
Left: sum of strengths; Right: average strength\\
\caption{Calibration plot}
\label{calibration_plot}
\end{figure}

Figure \ref{calibration_plot} presents the calibration plots for Small Teams data. To construct these plots, games are first grouped into bins based on their predicted winning probabilities. The x-axis represents the model's predicted winning probability for the victorious team, while the y-axis shows the actual empirical winning probability observed within each bin. The dots indicate the point estimates for each probability interval, and the dashed lines represent the corresponding 95\% confidence intervals. Figures \ref{calibration_plot}(a) and \ref{calibration_plot}(b) display the results where the victory condition is determined by the average score and the sum-up score, respectively. In both panels, the left plots showcase the sum of strengths approach, while the right plots depict the average strength approach.
The results show that, for both Figures \ref{calibration_plot}(a) and \ref{calibration_plot}(b), the sum of strengths approach yields predicted win probabilities that align closely to the actually rates when the predicted win probabilities are between $[0.5, 0.9)$. However, it is highly over-confident when the predicted win probabilities are in $[0.95, 1)$; moreover, the 95\% confident interval is very short, indicating that there is a relatively large number of games lying in this range. In contrast, the calibration plots of the average strength approach are generally reasonable.

%\begin{figure}
%\centering
%% "errPlot_smallteam_sumScore.png" and "errPlot_smallteam_aveScore.png" are generated by 
%% python3 elo_halo_sumScore.py 
%% python3 elo_halo_aveScore.py 
%\begin{tabular}{cc}
%  \includegraphics[width=.43\linewidth,height=5cm]{code/elo_halo_sumScore/errPlot_smallteam_sumScore.png} &
%  \includegraphics[width=.43\linewidth,height=5cm]{code/elo_halo_aveScore/errPlot_smallteam_aveScore.png} 
%\end{tabular}
%\smallskip
%\caption{Prediction errors for Small Teams data with the two-stage-Elo.}
%\label{fig:halo}
%\end{figure}

Finally, we remark that the results obtained here may not be expected in reality because if the conditions of victory for a game were changed from sum of individual score to average of individual score, it would change how people play. So, the conclusions need to be drawn with caution.

\subsection{Doubles matches}
\label{subsec:double}
We use two doubles datasets to evaluate the Elo-d, Glicko-d, and the traditional Elo
and Glicko, where Elo-d and Glicko-d refer to Algorithms \ref{algoEloD} and
\ref{algoGlickoD}, respectively, with $n_i=n_j=2$.
The first is a women beach volleyball data.\footnote{https://github.com/BigTimeStats/beach-volleyball}
As in \cite{glick18}, we take data in 2007-2014 as training set and that 
in 2015 as test set for prediction. Yet, since our purpose is not to 
compare probabilistic rating systems with FIVB system, the study here
is not restricted to matches involving teams having FIVB rankings from 2014.
The second is men's doubles tennis data from Association of Tennis Professionals (ATP).\footnote{https://www.flashscore.com/tennis/atp-doubles/}
%As in \cite{ing21}, 
We take data from 2010 to 2017 as training set, and data in 2018-2019 as 
test set for prediction.
%Though \cite{ing21} studies singles matches, here we consider doubles matches.

Table \ref{tab-data} presents some data statistics. 
For the beach volleyball data, 
totally there are 11,596 matches in which 9998 matches are in the training set 
and 1598 are in the test set. 
Of the 11,596 matches, there are 1030 distinct teams and 1047 
distinct players. The column ``(once)'' indicates the numbers of
teams/players appearing just once; that is,
224 out of the 1030 teams appear only once, and
210 out of the 1047 players appear only once.
% round(c(224/1030,210/1047),3)  # [1] 0.217 0.201
This gives the proportion of teams with only one appearance to be 224/1030 ($\approx$ 0.22), 
and the proportion of players with only one appearance to be 210/1047 ($\approx$ 0.20).
For the training data, there are 896 distinct teams with 911 distinct players;
%187 out of the 896 teams appear only once, and
%167 out of the 911 players appear only once.
and for the test data, there are 220 distinct teams with 373 distinct players.
The column ``(new)'' indicates the numbers of teams/players in the test set that have not
appeared in the training set; that is,
134 out of 220 teams and 136 out of 373 players in the test set
have not appeared in the training set.

For the tennis data, there are 12,430 matches in total, where 9859 matches are in training set 
and 2571 are in the test set. 
Among the 12,430 matches, there are 4645 distinct teams and 969 distinct players, where 1992 out of the 4645 teams appear only once, and
209 out of the 969 players appear only once.
% round(c(1992/4645,209/969),3)  # [1] 0.429 0.216
So, the proportion of teams making only one appearance is 1992/4645 ($\approx$ 0.43), 
and for players, the proportion is 209/969 ($\approx$ 0.22).
Among the training data, there are 3790 distinct teams
with 858 distinct players.
For the test data, there are 1126 distinct teams and 472 distinct players,
where 855 teams and 111 players have never appeared in the training data.

We made some comparisons of these two data.
Both data consist of about 12,000 matches.
While the tennis data has slightly fewer players, it has much more teams.
Define the team-to-player ratio as the ratio of team numbers to player numbers.
For doubles matches, if players
never change their partnerships, then the team-to-player ratio is 1/2.
A larger team-to-player ratio indicates that individual players are more likely form teams
with different players.
For tennis data, the ratio is 4645/969 $\approx$ 4.8;
in contrast to tennis data, the beach volleyball data has a much lower team-to-player ratio
1030/1047 $\approx$ 0.98.
% c(1030/1047,4645/969) [1] 0.9837631 4.7936017
Another viewpoint is from the proportions of one-appearance players and teams.
We find that
while the proportions of one-appearance-player in these two datasets are 
quite close (0.22 vs 0.20), 
the proportion of one-appearance-team in the tennis data is about twice as much as that in 
the beach volleyball data (0.43 vs 0.22).
We also note that, for beach volleyball data, the test set contains 134 teams/136 players
not appearing in the training set;
but for tennis data, though the test set contains 855 new teams, 
there are just 111 new players in the test set. 
As our proposed two-stage method would make use of individual's ability, most of the 855 teams would not be treated as entirely new teams. So, we expect that
our proposed two-stage method will make a larger improvement over the traditional approach on the tennis data.

\begin{table} \footnotesize
\caption{Data statistics} % (\# of teams and players appearing just once are in parentheses).
\centering
\hspace{1.2cm} Beach volleyball \hspace{5cm} Tennis\\
\begin{tabular}{lrrrrlrrr}
    & whole (\footnotesize{once}) & training & test (\footnotesize{new}) & & & whole (\footnotesize{once}) & training & test (\footnotesize{new})\\
\# matches & 11,596 \phantom{1000} & 9998 & 1598 \phantom{1000} & & & 12,430 \phantom{15000} & 9859 & 2571 \phantom{1000}\\
\# teams & 1030 (224)& 896 & 220 (134) & & &  \phantom{2500} 4645 (1992) & 3790 & 1126 (855)\\
\# players &1047 (210)& 911 & 373 (136) & & & 969 \phantom{1}(209) & 858 & 472 (111)\\
%\multicolumn{1}{l}{team-to-player ratio} & \multicolumn{3}{l}{0.98} & & & \multicolumn{3}{l}{\phantom{500} 4.8}\\
%\multicolumn{1}{l}{one-appearance-team} & \multicolumn{3}{l}{0.22} & & & \multicolumn{3}{l}{\phantom{500} 0.43}\\
%\multicolumn{1}{l}{one-appearance-player} & \multicolumn{3}{l}{0.20} & & & \multicolumn{3}{l}{\phantom{500} 0.22}
\multicolumn{1}{l}{team-to-player} & \multicolumn{3}{l}{1030/1047 $\approx$ 0.98} & & & \multicolumn{3}{l}{\phantom{500} 4645/969 $\approx$ 4.8}\\
\multicolumn{1}{l}{one-appear-team} & \multicolumn{3}{l}{224/1030 $\approx$ 0.22} & & & \multicolumn{3}{l}{\phantom{500} 1992/4645 $\approx$ 0.43}
%\multicolumn{1}{l}{one-appearance-player} & \multicolumn{3}{l}{210/1047 $\approx$ 0.20} & & & \multicolumn{3}{l}{\phantom{500} 209/969 $\approx$ 0.22}\\
\end{tabular}
\label{tab-data}
\end{table}

\subsubsection{Parameter settings and error rates calculation}
\label{ParameterSettings}
We set initial $\mu=1500$. For Elo system, we try various $K$ values ranging
from 18 to 80. With each $K$ in the pre-specified set, 
we calculate the total discrepancy based on the training set.
For Glicko, we need to determine the initial $\sigma$ and the constant $\nu^2$.
We try a variety of $(\sigma, \nu)$ values.
The total discrepancy is defined as
$$-\sum(s_{ij}\log \hat{p}_{ij} + (1-s_{ij}) \log(1-\hat{p}_{ij})),$$
where $s_{ij}=1$ if $i$ wins and 0 otherwise, $\hat{p}_{ij}$ is the expected win probability of $i$, and the summation is taken over all matches in the training set. The total discrepancy has been used in \cite{Glicko,glick01}.

We report the prediction error rates associated with the two smallest 
total discrepancy values based on the training set.
The prediction error rates are calculated in two manners.
(1) Long-term forecast: fix the estimated skills calculated at the end of training, 
and use them to forecast all matches in the test set.
(2) Rolling forecast: sequentially predict each game outcome and update 
skill ratings across the test set; and for Glicko, the prediction and update are performed period-wisely.
The long-term forecast has been used by \cite{glick18}. For both long-term and rolling forecasts, first we obtain $\hat{p}_{ij}$, the win probability of $i$ over $j$, prior to
a match in the test data. Then, a prediction is considered incorrect if $\hat{p}_{ij} > 0.5$
but $i$ loses, or $\hat{p}_{ij} < 0.5$ but $i$ wins.
With this, we obtain the prediction error rates for test data.
Matches with $\hat{p}_{ij}=\hat{p}_{ji}=0.5$ were inconclusive and hence ignored
from the calculation. 
To examine whether the reduction in prediction error is significant, we
conduct the McNemar test for 
$H_0: \pi_1 \leq \pi_0$ vs $H_1: \pi_1 > \pi_0$, 
where $\pi_0$ is the accuracy rate of the traditional approach, and
$\pi_1$ is that of the proposed two-stage method.

\subsubsection{Results}
\begin{figure}
\centering
% "errPlot_Elo_EloD.png" here are generated by 
% python3 doublesAverage.py volley.csv 0
% python3 doublesAverage.py volley.csv 1
% python3 doublesAverage.py tennis.csv 0
% python3 doublesAverage.py tennis.csv 1
\begin{tabular}{cc}
  \includegraphics[width=.43\linewidth,height=5cm]{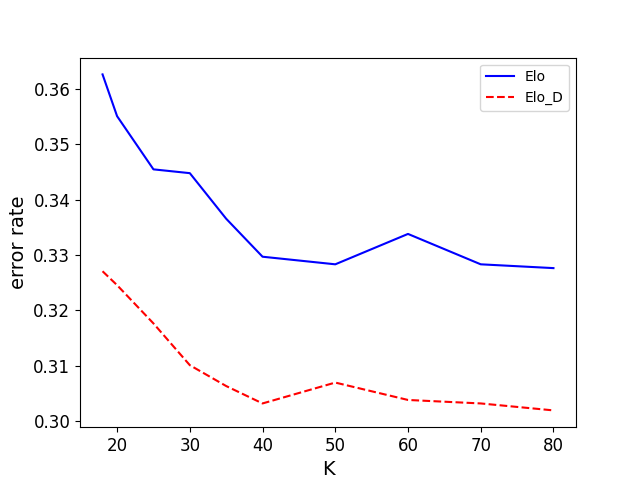} &
  \includegraphics[width=.43\linewidth,height=5cm]{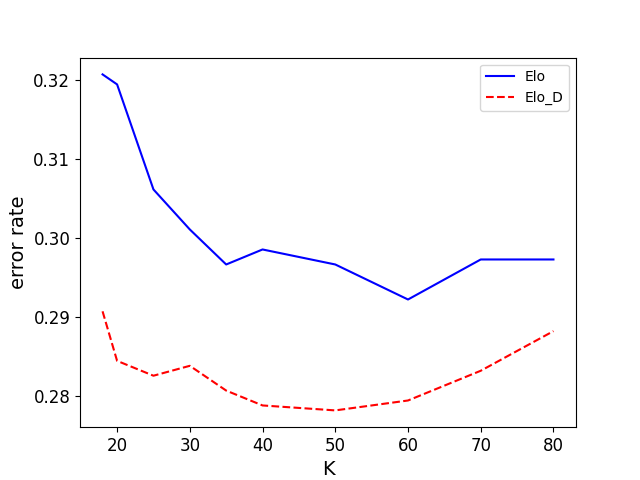} \\
\end{tabular}\\
\smallskip
(a) Beach volleyball data. Left: long-term forecast; Right: rolling forecast\\
\smallskip
\centering
\begin{tabular}{cc}
  \includegraphics[width=.43\linewidth,height=5cm]{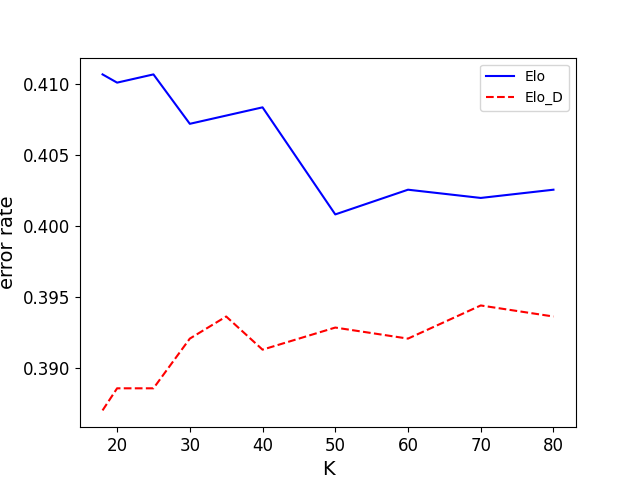} &
  \includegraphics[width=.43\linewidth,height=5cm]{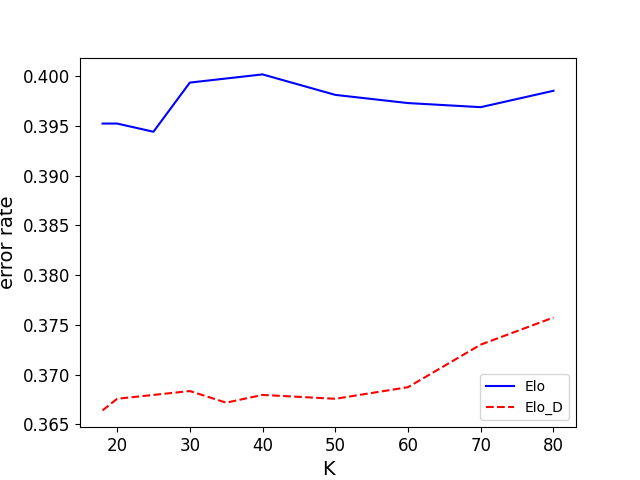} \\
\end{tabular}\\
\smallskip
(b) Tennis data. Left: long-term forecast; Right: rolling forecast\\
\caption{Prediction errors with Elo and Elo-d}
\label{interpurchase}
\end{figure}

For simplicity, throughout this section we refer to 
the traditional Elo as Elo and the traditional Glicko as Glicko.
Figure \ref{interpurchase} presents prediction error rates with Elo and Elo-d 
over a set of $K$ values ranging from around 20 to 80. 
It shows that, for both datasets and with whatever long-term of rolling forecasts, Elo-d consistently gives lower error 
rates across these $K$ values. 
For beach volleyball data, 
the results associated with the best $K$ values, around 50-60, are reported in 
Table \ref{tab-vol-err0}.
For tennis data, some details associated with the best $K$ values, 
around 25 to 30, are given in Table \ref{tab-ten-err0}.
The ``error'' and ``discrep'' values correspond to the error rate of test set
and the discrepancy is based on the training set. 
The prediction error rates associated with the two smallest discrepancy in
the training set are reported. 
For the case of the smallest discrepancy, we conduct the McNemar test for
testing whether the improvement of the proposed two-stage method is significant.
For instance, in Table \ref{tab-vol-err0}(a), the smallest discrepancies occur
at $K=60$ for both Elo and Elo-d.
The $p$-value of the test is reported in the column ``$p$-value.''
The column ``$K$'' is the $K$ factor of the Elo algorithm; ``ties'' reports the number of games in which the predicted win probabilities are 0.5 for both teams.
For Glicko algorithm, we present results with a variety of 
``period'' and ``$(\sigma, \nu)$'' combinations in 
Table \ref{tab-vol-err1} and Table \ref{tab-ten-err1}.
The McNemar test associated with the smallest discrepancy was conducted.
The $p$-values in Tables \ref{tab-vol-err0} and \ref{tab-ten-err0} are 0.000, 0.003, 0.000,
and 0.000, which show very strong evidences that $\pi_1 > \pi_0$; that is, Elo-d significantly yields greater prediction accuracy than the traditional Elo.
The $p$-values of the McNemar test for Glicko vs Glicko-d in 
Table \ref{tab-vol-err1}(a) and Table \ref{tab-ten-err1}(a)(b) are also very
significant. An exception is Table \ref{tab-vol-err1}(b), where $p$-value is about 0.07, 
a bit higher than significance level 0.05. This may be explained by the 
facts that the team-to-player ratio for beach volleyball is relatively small, 
meaning that players tend to team up with same partners,
and that there are fewer tie games with the rolling forecast setting.

There are much more ties with the long-term forecasting. For beach volleyball data, Table \ref{tab-vol-err0}(a) and Table \ref{tab-vol-err1}(a) show that there are 139 ties with the 
traditional method and only 5 ties with the two-stage approach; 
and for tennis data Table \ref{tab-ten-err0}(a) and Table \ref{tab-ten-err1}(a) show that there
are over 800 ties with the traditional method and no ties with the two-stage approach.
With rolling forecast, part (b) of Table \ref{tab-vol-err0} to Table \ref{tab-ten-err1} show that there are far fewer ties.
The larger ``ties'' values for the traditional method are due to treating A/B
and A/C as two entirely different teams.
For example, the team Barbora Hermannova/Marketa Slukova has played against
Giulia Toti/Laura Giombini exactly once in 2015, 
but neither team has appeared from 2007-2014. So,
when the two teams played against each other in 2015, the traditional method
treated them as two entirely new teams and assigned a
win probability of 0.5 to each of the two teams. 
However, all these four players have played several matches from 2007-2014.
Table \ref{tab-4players} presents wins and loses by those four players in the training set.
For instance, Hermannova has appeared in 109 matches in the training set,
the numbers of matches won and lost are 46 and 63, respectively;
see Table \ref{tab-4players} for more details.
By taking such information into account, the two-stage approach correctly
predicted that Barbora Hermannova/Marketa Slukova would defeat 
Giulia Toti/Laura Giombini, and the predicted win probability is as high as 0.95.

To sum up, the two-stage method performs better in terms of error rates than basic Elo and Glicko. A simple intuition is that the two-stage method provides ratings for both teams and individuals, while basic approach provides ratings only for teams and treats A/B and A/C as two entirely different teams.
Therefore, with the basic approach, the information of A's strength is not extracted from performance of A/B to infer the strength of A/C.
% c(100/sqrt(2), 120/sqrt(2), 80/sqrt(2)) [1] 70.71068  84.85281  56.56854
% c(300/sqrt(2), 280/sqrt(2),250/sqrt(2)) [1] 212.132 197.9899 176.7767

\begin{table} \footnotesize   
\caption{Prediction results with beach volleyball data. Left: Elo; Right: Elo-d.}
\centering
% see errRate_elo_eloD.txt and outputlatex under directory Hua1/code/Averagevolley_0 (generated by the command: python3 doublesAverage.py volley.csv 0) 
% McNemar_test.R
(a) Long-term forecast.\\
\begin{tabular}{lrrrrrlrrrr}
$K$ & error & discrep & ties & & & $K$ & error & discrep & ties & $p$-value\\
50 & 0.3283 & 0.5861 & 139 & & &  50 & 0.3070 & 0.5681 &   5&\\
60 & 0.3338 & 0.5857 & 139 & & &  60 & 0.3038 & 0.5680 &   5& 0.000\\
\end{tabular}\\
\smallskip

%\centering
% see errRate_only.txt under the same directory as (a) above
%(b) Update $\mu$ only.  Left: Ingram; Right: Ingram-D.
%\begin{tabular}{lrrrrrlrrr}
%$\sigma_{\rm team}$ & error & discrep & ties & & & $\sigma_{\rm ind}$ & error & discrep & ties\\
%105 & 0.3310 & 0.5858 & 139 & & & 140 & 0.3063 & 0.5683 &   5\\
%110 & 0.3331 & 0.5857 & 139 & & & 150 & 0.3045 & 0.5680 &   5\\
%\end{tabular}\\
%\smallskip

\centering
% see errRate_elo_eloD.txt and outputlatex under directory Hua1/code/Averagevolley_1 (generated by the command: python3 doublesAverage.py volley.csv 1)
(b) Rolling forecast.\\
\begin{tabular}{lrrrrrlrrrr}
$K$ & error & discrep & ties & & & $K$ & error & discrep & ties & $p$-value\\
 50 & 0.2966 & 0.5861 &  17 & & &  50 & 0.2782 & 0.5681 &   2 &\\
 60 & 0.2922 & 0.5857 &  17 & & &  60 & 0.2794 & 0.5680 &   2 & 0.003\\
\end{tabular}\\
\label{tab-vol-err0}
\end{table}

\begin{table} \footnotesize
\caption{Prediction results with tennis data. Left: Elo; Right: Elo-d.}
\centering
 % see errRate_elo_eloD.txt and outputlatex under directory Hua1/code/Averagetennis_0 (generated by the command: python3 doublesAverage.py tennis.csv 0)
(a) Long-term forecast.\\
\begin{tabular}{lrrrrrlrrrr}
$K$ & error & discrep & ties & & & $K$ & error & discrep & ties & $p$-value\\
25 & 0.4107 & 0.6579 & 847 & & & 20 & 0.3886 & 0.6381 &   0&\\
30 & 0.4072 & 0.6577 & 847 & & & 25 & 0.3886 & 0.6377 &   0& 0.000\\
\end{tabular}\\
\smallskip

%\centering
% see errRate_only.txt under the same directory as (a) above
%(b) Update $\mu$ only.  Left: Ingram; Right: Ingram-D.
%\begin{tabular}{lrrrrrlrrr}
%$\sigma_{\rm team}$ & error & discrep & ties & & & $\sigma_{\rm ind}$ & error & discrep & ties\\
%70 & 0.4089 & 0.6578 & 847 & & &  95 & 0.3890 & 0.6377 &   0\\
%75 & 0.4060 & 0.6577 & 847 & & & 100 & 0.3901 & 0.6377 &   0\\
%\end{tabular}\\
%\smallskip

\centering
% see errRate_elo_eloD.txt and outputlatex under directory Hua1/code/Averagetennis_1 (generated by the command: python3 doublesAverage.py tennis.csv 1)
(b) Rolling forecast.\\
\begin{tabular}{lrrrrrlrrrr}
$K$ & error & discrep & ties & & & $K$ & error & discrep & ties & $p$-value\\
25 & 0.3944 & 0.6579 & 142 & & &  20 & 0.3676 & 0.6381 &   0&\\
30 & 0.3993 & 0.6577 & 142 & & &  25 & 0.3680 & 0.6377 &   0&0.000\\
\end{tabular}\\
\label{tab-ten-err0}
\end{table}

\begin{table} \footnotesize   
\caption{Prediction results with beach volleyball data. Left: Glicko; Right: Glicko-d.}
\centering
% see errRateBest_both.txt under directory Hua1/code/AVEglickoOUTPUTvolley_0_0 (generated by the command: python3 glicko_doublesAverage.py volley.csv 0 0)
(a) Long-term forecast.
\begin{tabular}{llrrrrrlrrrr}
period & $(\sigma_{\rm team},\nu)$ & error & discrep & ties & & & $(\sigma_{\rm ind},\nu)$ & error & discrep & ties & $p$-value\\
1 & (300, 5) & 0.3317 & 0.5820 & 139 & & & (260, 8) & 0.3202 & 0.5751 &  5 & 0.000\\
  & (320, 5) & 0.3324 & 0.5820 & 139 & & & (300, 8) & 0.3214 & 0.5751 &  5 &\\
7 & (260, 10) & 0.3310 & 0.5833 & 139 & & & (300, 15) & 0.3208 & 0.5733 &  5&\\
  & (300, 15) & 0.3317 & 0.5838 & 139 & & & (320, 15) & 0.3220 & 0.5733 &  5&\\   
\end{tabular}\\
\smallskip

%\centering
% see errRate_only.txt under the same directory as (a) above
%(b) Update $\mu$ only.  Left: Ingram; Right: Ingram-D.
%\begin{tabular}{lrrrrrlrrr}
%$\sigma_{\rm team}$ & error & discrep & ties & & & $\sigma_{\rm ind}$ & error & discrep & ties\\
%105 & 0.2929 & 0.5858 &  17 & & & 140 & 0.2782 & 0.5683 &   2\\
%110 & 0.2935 & 0.5857 &  17 & & & 150 & 0.2794 & 0.5680 &   2\\
%\end{tabular}\\
%\smallskip

\centering
% see errRateBest_both.txt under directory Hua1/code/AVEglickoOUTPUTvolley_1_0 (generated by the command: python3 glicko_doublesAverage.py volley.csv 1 0)
(b) Rolling forecast.
\begin{tabular}{llrrrrrlrrrr}
period & $(\sigma_{\rm team},\nu)$ & error & discrep & ties & & & $(\sigma_{\rm ind},\nu)$ & error & discrep & ties & $p$-value\\
1 & (320, 5) & 0.3011 & 0.5820 &  27 & & & (300, 5) & 0.2888 & 0.5716 &  2& 0.070\\
  & (360, 5) & 0.3011 & 0.5822 &  27 & & & (320, 5) & 0.2895 & 0.5717 &  2&\\
7 & (250, 10) & 0.3024 & 0.5834 & 27 & & & (300, 10) & 0.2901 & 0.5720 &  2&\\
  & (260, 10) & 0.3017 & 0.5833 & 27 & & & (320, 10) & 0.2914 & 0.5720 &  2&\\ 
\end{tabular}\\
\smallskip
\label{tab-vol-err1}
\end{table}

\begin{table} \footnotesize  
\caption{Prediction results with tennis data. Left: Glicko; Right: Glicko-d.}
\centering
% see errRateBest_both.txt under directory Hua1/code/AVEglickoOUTPUTtennis_0_0 (generated by the command: python3 glicko_doublesAverage.py tennis.csv 0 0)
(a) Long-term forecast.\\
\begin{tabular}{llrrrrrlrrrr}
period & $(\sigma_{\rm team},\nu)$ & error & discrep & ties & & & $(\sigma_{\rm ind},\nu)$ & error & discrep & ties & $p$-value\\
1 & (80, 15) & 0.4066 & 0.6590 & 847 & & & (100, 5) & 0.3909 & 0.6420 &  0&\\
  & (100, 0) & 0.4066 & 0.6574 & 847 & & & (120, 5) & 0.3917 & 0.6419 &  0& 0.000\\
7 & (80, 15) & 0.4060 & 0.6587 & 847 & & & (100, 10) & 0.3913 & 0.6398 &  0&\\
  & (100, 0) & 0.4066 & 0.6574 & 847 & & & (120, 10) & 0.3932 & 0.6396 &  0&\\ 
\end{tabular}\\
\smallskip

%\centering
% see errRate_only.txt under the same directory as (a) above
%(b) Update $\mu$ only.  Left: Ingram; Right: Ingram-D.
%\begin{tabular}{lrrrrrlrrr}
%$\sigma_{\rm team}$ & error & discrep & ties & & & $\sigma_{\rm ind}$ & error & discrep & ties\\
%70 & 0.3969 & 0.6578 & 142 & & &  95 & 0.3687 & 0.6377 &   0\\
%75 & 0.3993 & 0.6577 & 142 & & & 100 & 0.3691 & 0.6377 &   0\\
%\end{tabular}\\
%\smallskip

\centering
% see errRateBest_both.txt under directory Hua1/code/AVEglickoOUTPUTtennis_1_0 (generated by the command: python3 glicko_doublesAverage.py tennis.csv 1 0)
(b) Rolling forecast.\\
\begin{tabular}{llrrrrrlrrrr}
period & $(\sigma_{\rm team},\nu)$ & error & discrep & ties & & & $(\sigma_{\rm ind},\nu)$ & error & discrep & ties & $p$-value\\
1 & (80, 5) & 0.3920 & 0.6586 & 206 & & & (100, 5) & 0.3695 & 0.6420 &   0&\\
 & (100, 0) & 0.3899 & 0.6574 & 206 & & & (120, 5) & 0.3687 & 0.6419 &   0& 0.000\\
7 & (100, 8) & 0.3852 & 0.6575 & 206 & & & (140, 5) & 0.3656 & 0.6383 &   0&\\
 & (120, 5) & 0.3860 & 0.6575 & 206 & & & (150, 5) & 0.3652 & 0.6384 &   0&\\
\end{tabular}\\
\smallskip
\label{tab-ten-err1}
\end{table}

\begin{table} %\footnotesize
\caption{Wins and loses by Hermannova, Slukova, Toti and Giombini in the training set.}
\centering
% see Graduate/JingRu% calib.R
\begin{tabular}{lrrrr}
 & Hermannova & Slukova & Toti & Giombini\\
win & 46 & 158 & 2 & 41\\
lose & 63 & 97 & 18 & 69\\
total & 109 & 255 & 20 & 110
\end{tabular}
\label{tab-4players}
\end{table}

\subsection{Simulation}
\label{subsec:simu}
The unequal weights can be applied in some circumstances; for instance, 
the captain or a certain role of a team may be more crucial and deserve a larger weight.
%Since the determination of the weights may require some domain knowledge, here
Here we conduct simulation studies to evaluate the two-stage Elo in Algorithm 2 with unequal weights. 
Suppose that there are 100 players in total. 
We generate the true rating of each player from $N(1500, 300^2)$. 
Consider head-to-head matches with 5 players on each group. 
For each match, 5 players are randomly selected from the 100 players to form 
team 1, and another 5 players form team 2. 
For $i=1, 2$, the strength of team $i$ is set to 
$\mu_{i} = \Sigma_{j=1}^{5}\alpha_{i}\mu_{ij}$,
where the true weight of the first player is set to $\alpha_{1} = 0.4$, and the weights of
the remaining players are all 0.15, found by $(1-\alpha_{1})/4$.
Let the win probability of team 1 over team 2 be 
$p_{12} = 1/(1+e^{-b(\mu_{1} - \mu_{2})})$ with $b=\log(10)/400$.
The game outcome is determined by a $S$, Bernoulli variate with success probability
$p_{12}$; set the winner as team 1 if $S=1$, and team 2 if $S=0$.
A total of 10,000 matches are generated.

% In the experiment of 2 vs 2, assume that the first player has a more important role, and the true weight of the first player is set to $\alpha_{1} =0.75$.
% Table \ref{tab:simu1}(a) reports test errors using various $\alpha_{1}$ values for updating the ratings. 

Table \ref{tab:simu} reports test errors with rolling forecast where all 
10,000 matches were predicted. 
The calculation of test errors is as in Section \ref{ParameterSettings}.
To update the ratings, we set initial $\mu=1500$
and try various $\alpha_{1}$ values in
$\{0.2, 0.3, 0.4, 0.5, 0.6\}$, and set 
$\alpha_2=\alpha_3=\alpha_4=\alpha_5=(1-\alpha_{1})/4$. 
Note that the value of $\alpha_{1} =0.2$ corresponds to using equal weights for
updating the ratings.
The Elo's $K$ factor is set to 18 and 25. 
%The results with ``fixed $p_{ij}$'' are
%test errors when the first 4000 matches were used as the training set and 
%the remaining 6000 as the test set
We found that smaller prediction errors are attained when the $\alpha_{1}$ 
values in the updating rules are between 0.4 and 0.6. This shows that the
unequal weights update outperforms the equal weight one. 
In practical applications, the best choice of $\alpha_1$ value may be
determined from a training set.
\begin{table}  \footnotesize
\caption{Prediction errors for simulation of 5 vs 5.\\
(true $\alpha_1=0.4$ for generating data)}
\smallskip
 % see latex.txt under directory Hua1/code/output_elo_simu1 (generated by the command: python3 elo_simu1.py) 
 % see latex.txt under directory Hua1/code/output_elo_simu2 (generated by the command: python3 elo_simu2.py) 
%\centering
%(a) Simulation 1: 2 vs 2\\
%\begin{tabular}{lrrrrrrrr}
%$\alpha_{1}$ & 0.00 & 0.30 & 0.50 & 0.60 & 0.75 & 0.85 & 0.90 &1.00\\ 
%fixed $p_{ij}$ & 0.3155 & 0.2820 & 0.2738 & 0.2712 & 0.2670 & 0.2673 & 0.2668 &0.2680\\ 
%rolling forecast & 0.3305 & 0.2919 & 0.2791 & 0.2745 & 0.2720 & 0.2722 & 0.2722 &0.2733\\ 
%\end{tabular}\\
%\smallskip
%(b) Simulation 2: 5 vs 5\\
\centering
\begin{tabular}{lrrrrrrrr}
$\alpha_{1}$ (for updating) & 0.20 & 0.30 & 0.40 & 0.50 & 0.60 \\ 
%fixed $p_{ij}$ & 0.3203 & 0.3205 & 0.3183 & 0.3168 & 0.3177 \\ 
%rolling forecast & 0.3286 & 0.3281 & 0.3272 & 0.3275 & 0.3277 \\ 
$K=18$ & 0.3278 & 0.3278 & 0.3263 & 0.3246 & 0.3257 \\ 
$K=25$ & 0.3280 & 0.3276 & 0.3270 & 0.3274 & 0.3267 
\end{tabular}
\label{tab:simu}
\end{table}

%All computations here are available at \url{}

\section{Concluding remarks}
\label{Remarks}
We have presented a general Bayesian two-stage rating framework and showed how it can be
united with many existing two-player rating systems.
%the variance incorporated system by \cite{hua24}, among others.
%Though the development here is confined to head-to-head games, the results of
Although the focus here has been head-to-head games, the basic framework in 
Algorithm \ref{algo1} actually holds for games with multiple teams in a match.
The team sizes are allowed to be unequal, which is quite common in online games. Aside from Halo analyzed in this paper, Enemy Territory \citep{JEM08} and Gears of War \citep{minka2018trueskill} are also online games for which our method can be applied to.
Furthermore, for many extensions of Elo and Glicko, for instance, 
\cite{stephen2016} or systems that take covariates into consideration,
it is straightforward to incorporate them into the first stage of our framework,
as long as a team's strength is defined as a weighted sum of individual
members' strengths.
Experiments on game data with uneven team size revealed a very strong evidence
that defining team strength as the sum of individual strengths may
be over-confident in its prediction.
For doubles tennis and beach volleyball datasets, our experiments showed
that the proposed two-stage approach substantially improved over the traditional method,
and the improvements are very statistically significant in almost all cases considered.
As the latter outperformed the non-probabilistic 
point accumulation system of FIVB competition \citep{glick18}, our approach may
further improve over the non-probabilistic system.

Some questions deserve further study.
First, Theorem \ref{thm1} assumes that
each player only joins one team during an updating period. 
It may be possible to relax this assumption. Currently, we are able to obtain 
a mean update equation analogous to \eqref{ei}, but 
the update equation for variance is likely to be more complicated. 
We hope to report the details in a separate paper.
Second, in settings where competition outcomes
depends more on certain players on the team, our
simulation study in Section \ref{subsec:simu} simply takes the largest weight $\alpha_1$
to be a pre-specified value, and sets the remaining weights as 
$\alpha_j=(1-\alpha_1)/(\mbox{team size } -1)$. 
It is of interest to explore other weight schemes.
For instance, for games in which players play different roles on a team,
one may consider different weights for different roles; 
and for games where the roles are the same, 
one may assign larger weights to stronger players or players who spent more time
on the game. 
The determination of the weight
schemes is likely to depend on the game design. 
And whatever the weights are,
once they are available, our proposed two-stage method can be applied.
Third, though we have assumed that the prior distributions of the team members' strengths are independent, it is possible to relax the assumption and consider competition and cooperation interactions among them. We leave it as future work.
% For instance, Huo (2023) defined the overall team rating as a
% smooth maximum function (smooth-max) of the individual players' ratings and a smooth parameter. 

%All computations here are available at
%\url{http://www3.nccu.edu.tw/~chweng/publication.htm}

\newpage
\appendix
\section{Review of Woodroofe-Stein's identity}
\label{app0}
Stein \citep{st:es} stated a simple lemma concerned with the
expectation with respect to a normal distribution.
\cite{wo:ve89} developed a version of Stein's identity
concerning $Eh(\bZ)$, the expectation of a function $h(\bz)$
with respect to a probability density of the form in \eqref{eq:zandf} below.
\cite{wenglin} called this identity as Woodroofe-Stein's identity.

As the expression of $Eh(\bZ)$ for a general $h$ involves complex notation,
for the purpose of our theoretical justification, 
below we only state results about the mean and the covariance matrix.
To fix ideas, let $\bZ = [ Z_1 , \ldots , Z_p ]^T$ be a
$p$-dimensional random vector with the probability density
\begin{equation}
C \phi_p(\bz) f(\bz),
\label{eq:zandf}
  \end{equation}
where
%$$C=\left(\int \phi_p(\bz) f(\bz) d\bz\right)^{-1}$$
$C$ is the normalizing constant and $\phi_p(\bz)$ is the
density of a $p$-variate standard normal variate.
Suppose $f$ is twice continuously differentiable.
Then,
\begin{eqnarray}
\label{mean_Z}
E[\bZ] &=& E\left[\frac{\nabla f(\bZ)}{f(\bZ)}\right],\\
\label{cov_Z}
E[Z_i Z_j] &=& 
\delta_{ij} + E\left[\frac{\nabla^2 f(\bZ)}{f(\bZ)}\right]_{ij}, \quad
i, j = 1, \ldots, p,
\end{eqnarray}
where $\delta_{ij}=1$ if $i=j$ and 0 otherwise,
and $[\cdot]_{ij}$ indicates the $(i,j)$ component of a matrix.

\section{Proof of Theorem \ref{thm1}}
\label{app1}
We extend the results of \cite{wenglin} in two ways: 
one is to define the team strength as a weighted sum of strengths, 
and the other is to allow the skill to be updated after an updating period.
The basic structure of the proof is similar. So, below we only describe the
main steps.

Suppose there are $m$ games played by $k$ teams during the updating period.
Let $Z_i$ and $\bar{Z}_{iq}$ be the normalized quantities of the 
random variables $\theta_i$ and $\theta_{iq}$, respectively; that is,
\begin{equation}
 Z_{i}=\frac{\theta_{i}-\mu_{i}}{\sigma_{i}} \quad \mbox{and} \quad
  \bar{Z}_{iq}=\frac{\theta_{iq}-\mu_{iq}}{\sigma_{iq}}.
  \label{zij}
\end{equation}
From here, it is straightforward to derive the relation 
between $Z_i$ and $\bar{Z}_{iq}$:
\begin{equation}
  Z_i =
\frac{\theta_i - \mu_i}
{\sigma_i}
=
\frac{\sum_{q=1}^{n_i} \alpha_{iq} \sigma_{iq} \bar{Z}_{iq}}
{\sigma_i}.
\label{ZiandZij}
\end{equation}
Let $\bz=(z_1, ..., z_k)$ and
$\bar{\bz} = (\bar{z}_{11},...,\bar{z}_{1n_1}, \bar{z}_{21},...,\bar{z}_{2 n_2},...,\bar{z}_{k1},...,\bar{z}_{k n_k})$. 
So,
\begin{align}
(z_1, ..., z_k)=
(z_1(\bar{\bz}), ..., z_k(\bar{\bz})).
%\left(\sum_{j=1}^{2} \frac{\alpha_{1j}\sigma_{1j} \bar{z}_{1j}}{\sigma_1}, \ldots, \sum_{j=1}^{2} \frac{\alpha_{kj}\sigma_{kj} \bar{z}_{kj}}{\sigma_k}\right).
\label{bz2bzbar}
\end{align}
Suppose that team $i$ appears in $m$ games in the rating period and let
$D$ denote the game outcomes. 
Let $\ell_l(\btheta)$ be the likelihood function for the $l$th game outcome. 
By the relation between $Z_i$ and $\theta_i$ in \eqref{zij}
and the relation between $\bz$ and $\bar{\bz}$ in \eqref{bz2bzbar}, 
we can write 
$\ell_l(\btheta)=\ell_l(\btheta(\bz))=f_l(\bz)=\bar{f}_l(\bar{\bz})$.
Assume that the $m$ games are independent.
Then, the likelihood function based on these $m$ games is
$$f(\bz)=\prod_{l=1}^m f_l(\bz) 
 =\prod_{l=1}^m \bar{f}_l(\bar{\bz})
 = \bar{f}(\bar{\bz}).$$

Some equations are needed.
First, from the relation between $Z_i$ and $\bar{Z}_{iq}$ 
in \eqref{ZiandZij}, we have
\begin{align*}
&\frac{\partial z_i}{\partial \bar{z}_{iq}}
= \frac{\alpha_{iq} \sigma_{iq}}{\sigma_i};
%\label{partZiZij}
\end{align*}
and together with chain rule and the relation $f_l(\bz)=\bar{f}_l(\bar{\bz})$, 
we obtain
\begin{align}
& \frac{\partial \bar{f}_l(\bar{\bz})}{\partial \bar{z}_{iq}}
= 
\frac{\partial z_i}{\partial \bar{z}_{iq}} 
\frac{\partial \bar{f}_l(\bar{\bz})}{\partial z_i}
= 
\frac{\partial z_i}{\partial \bar{z}_{iq}} 
\frac{\partial f_l(\bz)}{\partial z_i}
=\frac{\alpha_{iq}\sigma_{iq}}{\sigma_i} \frac{\partial f_l(\bz)}{\partial z_i},
\label{partial1}
\end{align}
\begin{align}
& \frac{\partial \bar{f}^2_l(\bar{\bz})}{\partial \bar{\bz}_{iq}^2}
%=
%\frac{\partial}{\partial \bar{z}_{iq}} \left(\frac{\partial \bar{f}_l(\bar{\bz})}{\partial \bar{z}_{iq}}\right)
%=\frac{\alpha_{iq} \sigma_{iq}}{\sigma_i} \frac{\partial}{\partial \bar{z}_{iq}} \left(\frac{\partial f_l(\bz)}{\partial z_i}\right)
= \left(\frac{\alpha_{iq}\sigma_{iq}}{\sigma_i}\right)^2
\frac{\partial f^2_l(\bz)}{\partial z^2_i}.
\label{partial2}
\end{align}
Moreover, by straightforward calculation, we have
\begin{subequations}
\begin{align}
& \frac{\partial \log f(\bz)}{\partial z_i}
=\frac{\partial f(\bz)/\partial z_i}{f(\bz)}
= \sum_{l=1}^m\frac{\partial f_l(\bz)/\partial z_i}{f_l(\bz)},
%\label{plogf}
\nonumber
\\
& 
\frac{\partial \log \bar{f}(\bar{\bz})}{\partial \bar{z}_{iq}}
=\frac{\partial \bar{f}(\bar{\bz})/\partial \bar{z}_{iq}}{\bar{f}(\bar{\bz})}
= \sum_{l=1}^m\frac{\partial \bar{f}_l(\bar{\bz})/\partial \bar{z}_{iq}}{\bar{f}_l(\bar{\bz})},
%\label{plogfbar}
\nonumber
\end{align}
\end{subequations}
\begin{subequations}
\begin{align}
 \frac{\partial^2 \log f(\bz)}{\partial z_i^2}
%&= \frac{\partial}{\partial z_i} \left(\frac{\partial \log f(\bz)}{\partial z_i}\right)
%= \frac{\partial}{\partial z_i} \left(\frac{\partial f(\bz)/\partial z_i}{f(\bz)}\right)
%=
%\frac{\partial^2 f(\bz)/\partial z_i^2}{f(\bz)}- \left(\frac{\partial f(\bz)/\partial z_i}{f(\bz)}\right)^2
%\\
&= \sum_{\ell = 1}^m \frac{\partial^2 f_\ell(\bz)/\partial z_i^2}{f_\ell (\bz)} - 
\left(\sum_{\ell = 1}^{m} \frac{\partial f_\ell (\bz) / \partial z_i}{f_\ell (\bz)} \right)^2,
\nonumber
%\label{p2logf}
\\
 \frac{\partial^2 \log \bar{f}(\bar{\bz})}{\partial \bar{z}_{iq}^2}
%&= \frac{\partial}{\partial \bar{z}_{iq}} \left(\frac{\partial \log \bar{f}(\bar{\bz})}{\partial \bar{z}_{iq}}\right)
%=
%\frac{\partial^2 \bar{f}(\bar{\bz})/\partial \bar{z}_{iq}^2}{\bar{f}(\bar{\bz})}- \left(\frac{\partial \bar{f}(\bar{\bz})/\partial \bar{\bz}_{iq}}{\bar{f}(\bar{\bz})}\right)^2 
%\\
&=
\sum_{\ell = 1}^m \frac{\partial^2 \bar{f}_\ell (\bar{z})/\partial \bar{z}_{iq}^2}{\bar{f}_\ell(\bar{z})} - \left(\sum_{\ell = 1}^m \frac{\partial \bar{f}_\ell (\bar{z})/\partial \bar{z}_{iq}}{\bar{f}_\ell (\bar{z})}\right)^2.
%\label{p2logfbar}
\nonumber
\end{align}
\end{subequations}
From these, we can establish \eqref{ei} and \eqref{vi}.

We note that if a player joins more than one team during the updating period, 
say team $i$ and team $j$, then the application of chain rule in the 
first equality of \eqref{partial1} should contain not only 
$\partial \bar{f}_{\ell}(\bar{z})/\partial z_i$, 
but also $\partial \bar{f}_{\ell}(\bar{z})/\partial z_j$; 
and similarity for \eqref{partial2}.

\section{Proof of Proposition \ref{prop1}}
\label{app2}
From Algorithm \ref{algoEloD}, the win probability has the form %\eqref{pi_EloD}, 
\begin{align*}
& \hat{p}_{ij} = \frac{1}{1+e^{-b(\mu_i -\mu_j)}}.
%\label{pi_EloD}
\end{align*}
So, the win probability of team $i$ over team $j$ depends on strengths 
only through the strength difference between the two teams. 
Let $\zeta_{r}^{\rm ave(t)}$ and $\zeta_{r}^{\rm sum(t)}$ denote the mean strength of 
player $r$ after the update of the $t$-th match, using the average and the sum-up approaches, respectively.
Let $R$ and $S$ be two competing teams, where $R$ consists of players $(r_1,...,r_n)$ 
and $S$ consists of players $(s_1,...,s_n)$. 
It suffices to show that the strength difference between any two competing teams
is the same for both the average and the sum-up approaches. 
Recall from Section 3.2.2, for the sum-up approach and the average approach, we have
\begin{align} 
& \mu_{iq}' = \mu_{iq} + \frac{1}{n_i} \Omega_i
\quad {\rm and} \quad
\mu_{iq}' = \mu_{iq} + \Omega_i,
\label{elo_iq_app'}
\end{align}
respectively.
Let $a_r^{\rm ave(t)}$ and $a_r^{\rm sum(t)}$ 
be the total adjustment to player $r$ after the update of the first $t$ matches,
with the average and the sum-up approaches, respectively.
Then,
$a_r^{\rm ave(t)} = n a_r^{\rm sum(t)}$; hence,
\begin{align}
\zeta_{r}^{\rm ave(t)} = \mu_0 + a_r^{\rm ave(t)},
\label{mu_ave}
\end{align}
\begin{align}
\zeta_{r}^{\rm sum(t)} = \mu_0 + a_r^{\rm sum(t)} 
= \mu_0 + \frac{a_r^{\rm ave(t)}}{n}.
\label{mu_sum}
\end{align}
Particularly, if player $r$ has not played in the first $t$ matches, 
then $a_r^{\rm ave(t)} = 0$. 
Now, by \eqref{mu_ave}, 
the strength difference between $R$ and $S$ with the average approach is
\begin{align}
&\frac{1}{n}\left(\zeta_{r_1}^{\rm ave(t)} +...+ \zeta_{r_n}^{\rm ave(t)}\right) 
- \frac{1}{n}\left(\zeta_{s_1}^{\rm ave(t)} +...+ \zeta_{s_n}^{\rm ave(t)}\right)
\nonumber\\ 
=& \frac{1}{n}\left((a_{r_1}^{\rm ave})^{(t)} +...+ (a_{r_2}^{\rm ave})^{(t)} - 
(a_{s_1}^{\rm ave})^{(t)} - ...- (a_{s_n}^{\rm ave})^{(t)}\right),
\label{RSdiff}
\end{align}
and by \eqref{mu_sum}, 
the strength difference between $R$ and $S$ with the sum-up approach is
\begin{align*}
&\left(\zeta_{r_1}^{\rm sum(t)} +...+ \zeta_{r_n}^{\rm sum(t)}\right) - 
\left(\zeta_{s_1}^{\rm sum(t)} +...+ \zeta_{s_n}^{\rm sum(t)}\right)\\ 
=& \left((a_{r_1}^{\rm ave})^{(t)}/n +...+ (a_{r_n}^{\rm ave})^{(t)}/n - 
(a_{s_1}^{\rm ave})^{(t)}/n - (a_{s_n}^{\rm ave})^{(t)}/n\right),
\end{align*}
which equals to \eqref{RSdiff}.
Thus, the strength differences based on the average and the sum-up approaches are the same.
This completes the proof.

\section{Proof of Proposition \ref{prop2}}
\label{app3}
For the Glicko system,%From \eqref{p_ij}, 
the estimated win probabilities with the average and the sum-up
approaches can be written as 
\begin{align}
\hat{p}_{ij}^{\rm ave}=\frac{1}{1+ 10^{-g((\sigma^{\rm ave}_j)^2)(\mu_i^{\rm ave}-\mu_j^{\rm ave})/400}}, \quad
\hat{p}_{ij}^{\rm sum}=\frac{1}{1+ 10^{-g((\sigma^{\rm sum}_j)^2)(\mu_i^{\rm sum}-\mu_j^{\rm sum})/400}}.
\end{align}
At the beginning of the first updating period, we have
$\mu_i^{\rm ave}=\mu_j^{\rm ave}$ and $\mu_i^{\rm sum}=\mu_j^{\rm sum}$; hence
$\hat{p}_{ij}^{\rm ave}= \hat{p}_{ij}^{\rm sum}=1/2$.
Further, recall that the team variance is
$\sigma_i^2=\sum_{q=1}^{n_i} \alpha_{iq}^2 \sigma_{iq}^2$, where $n_1=n_2=n$.
%For notational simplicity, we take $n=2$. 
So, with the average strength, we have $\alpha_{iq}=1/n$ for all $q$
and
$(\sigma_i^{\rm ave})^2=\sum_{q=1}^{n} (1/n)^2 (\sigma_{iq}^{\rm ave})^2$;
and with the total strength, we have $\alpha_{iq}=1$ for all $q$ and
$(\sigma_i^{\rm sum})^2=\sum_{q=1}^{n} (\sigma_{iq}^{\rm sum})^2$;
together with the assumed initial standard deviations 
$\sigma_{iq}^{\rm ave} = n \sigma_{iq}^{\rm sum}$,
the initial team variances are
\begin{align}
& (\sigma_i^{\rm ave})^2=\sum_{q=1}^n (1/n^2) (\sigma_{iq}^{\rm ave})^2
=\sum_{q=1}^n (1/n^2) (n\sigma_{iq}^{\rm sum})^2
=\sum_{q=1}^n (\sigma_{iq}^{\rm sum})^2
=(\sigma_i^{\rm sum})^2.
\label{ss}
\end{align}
With $\hat{p}_{ij}^{\rm ave}= \hat{p}_{ij}^{\rm sum}$, 
$(\sigma_i^{\rm ave})^2 =(\sigma_i^{\rm sum})^2$, and the formulas of
$\Omega_i$ and $\Delta_i$ in Algorithm \ref{algoGlickoD}, 
we have $\Omega_i^{\rm ave} =\Omega_i^{\rm sum}$ and 
$\Delta_i^{\rm ave} =\Delta_i^{\rm sum}$. 

To show that $\hat{p}_{ij}^{\rm ave}= \hat{p}_{ij}^{\rm sum}$ 
for the subsequent updating periods,
it suffices to show that, after strength adjustment,
the average strength and the total strength approaches still have 
the same strength difference between two competing teams and the same team variance;
that is, $(\sigma_i^{\rm ave})^2 = (\sigma_i^{\rm sum})^2$ and 
$\mu_i^{\rm ave}-\mu_j^{\rm ave} =\mu_i^{\rm sum}-\mu_j^{\rm sum}$.
To see it, first, after updating strength, the adjustment to $\mu_{iq}$ is 
$\alpha_{iq} (\sigma_{iq}/\sigma_i)^2 \Omega_i$.
So, for the average approach and the total approach, such adjustments are 
$(1/n)(\sigma^{\rm ave}_{iq}/\sigma^{\rm ave}_i)^2 \Omega_i^{\rm ave}$
and
$(\sigma^{\rm sum}_{iq}/\sigma^{\rm sum}_i)^2 \Omega_i^{\rm sum}$, 
respectively, where
\begin{align*}
(1/n)(\sigma^{\rm ave}_{iq}/\sigma^{\rm ave}_i)^2 \Omega_i^{\rm ave}
=(1/n)(n\sigma^{\rm sum}_{iq}/\sigma^{\rm sum}_i)^2 \Omega_i^{\rm sum}
=n(\sigma^{\rm sum}_{iq}/\sigma^{\rm sum}_i)^2 \Omega_i^{\rm sum}.
\end{align*}
Let $\zeta_{r}^{\rm ave(t)}$ and $\zeta_{r}^{\rm sum(t)}$ denote the mean strength of
player $r$ after the strength update. 
Then, similar to the proof of Proposition \ref{prop1}, 
for two teams $(r_1,...,r_n)$ and $(s_1,...,s_n)$, we can obtain
\begin{align*}
&\frac{1}{n}\left(\zeta_{r_1}^{\rm ave(t)} +...+ \zeta_{r_n}^{\rm ave(t)}\right) - 
\frac{1}{n}\left(\zeta_{s_1}^{\rm ave(t)} + ...+ \zeta_{s_n}^{\rm ave(t)}\right)\\
=& 
\left(\zeta_{r_1}^{\rm sum(t)} + ...+ \zeta_{r_n}^{\rm sum(t)}\right) - 
\left(\zeta_{s_1}^{\rm sum(t)} + ...+\zeta_{s_n}^{\rm sum(t)}\right),
\end{align*}
which implies that after strength adjustment we still have
$\mu_i^{\rm ave}-\mu_j^{\rm ave} =\mu_i^{\rm sum}-\mu_j^{\rm sum}$.
Next, from the individual variance update formula in step 3(b) of 
Algorithm 3, we have
\begin{align*}
((\sigma^{\rm ave}_{iq})^2)' 
& = (\sigma^{\rm ave}_{iq})^2 
\left(1-\frac{(1/n)^2 (\sigma^{\rm ave}_{iq})^2}{(\sigma^{\rm ave}_i)^2} \Delta^{\rm ave}_i\right) + (\nu^{\rm ave})^2\\
& = (n \sigma^{\rm sum}_{iq})^2 
\left(1-\frac{(1/n)^2 (n \sigma^{\rm sum}_{iq})^2}{(\sigma^{\rm sum}_i)^2} \Delta^{\rm sum}_i\right) + (n \nu^{\rm sum})^2\\
& = n^2 \left\{(\sigma^{\rm sum}_{iq})^2 
\left(1-\frac{(\sigma^{\rm sum}_{iq})^2}{(\sigma^{\rm sum}_i)^2} \Delta^{\rm sum}_i\right) 
+ (\nu^{\rm sum})^2\right\}\\
& = n^2 ((\sigma^{\rm sum}_{iq})^2)'; 
\end{align*}
hence
$(\sigma^{\rm ave}_{iq})' = n(\sigma^{\rm sum}_{iq})'$. 
Now, with similar derivation as \eqref{ss}, we obtain that
$(\sigma_i^{\rm ave})^2 = (\sigma_i^{\rm sum})^2$ after strength adjustment.
This completes the proof.

\vskip 0.2in
\bibliography{sample}

\begin{thebibliography}{}
\bibitem[\protect\citeauthoryear{Agresti}{Agresti}{2002}]{agresti02}
Agresti, A. (2002).
\newblock {\em {Categorical Data Analysis}\/} (2nd ed.).
\newblock Wiley-Interscience.

\bibitem[\protect\citeauthoryear{Bradley and Terry}{Bradley and
  Terry}{1952}]{RB52a}
Bradley, R. and M.~Terry (1952).
\newblock The rank analysis of incomplete block designs: I. the method of
  paired comparisons.
\newblock {\em Biometrika\/}~{\em 39}, 324--345.

\bibitem[\protect\citeauthoryear{Dangauthier, Herbrich, Minka, and Graepel}{Dangauthier
  et~al.}{2007}]{TTT07}
Dangauthier, P., R.~Herbrich, T.~Minka, and T.~Graepel (2007).
\newblock TrueSkill Through Time: Revisiting the History of Chess
\newblock {\em Advances in Neural Information Processing Systems 20}.

\bibitem[\protect\citeauthoryear{Dietterich}{Dietterich}{1998}]{diet98}
Dietterich, T.~G. (1998).
\newblock Approximate statistical tests for comparing supervised classification
  learning algorithms.
\newblock {\em Neural computation\/}~{\em 10\/}(7), 1895--1923.

\bibitem[\protect\citeauthoryear{Elo}{Elo}{1978}]{elo1978}
Elo, A.~E. (1978).
\newblock The rating of chessplayers, past and present.
\newblock {\em Arco Pub.\/}.

\bibitem[\protect\citeauthoryear{Glickman}{Glickman}{1999}]{Glicko}
Glickman, M.~E. (1999).
\newblock Parameter estimation in large dynamic paired comparison experiments.
\newblock {\em Applied Statistics\/}~{\em 48\/}(3), 377--394.

\bibitem[\protect\citeauthoryear{Glickman}{Glickman}{2001}]{glick01}
Glickman, M.~E. (2001).
\newblock Dynamic paired comparison models with stochastic variances.
\newblock {\em Journal of Applied Statistics\/}~{\em 28\/}(6), 673--689.

\bibitem[\protect\citeauthoryear{Glickman, Hennessy, and Bent}{Glickman
  et~al.}{2018}]{glick18}
Glickman, M.~E., J.~Hennessy, and A.~Bent (2018).
\newblock A comparison of rating systems for competitive women's beach
  volleyball.
\newblock {\em Statistica Applicata-Italian Journal of Applied
  Statistics\/}~(2), 233--254.

\bibitem[\protect\citeauthoryear{Herbrich, Minka, and Graepel}{Herbrich
  et~al.}{2006}]{RH06a}
Herbrich, R., T.~Minka, and T.~Graepel (2006).
\newblock True{S}kill{$^{\rm {TM}}$}: A {B}ayesian skill rating system.
\newblock {\em Advances in Neural Information Processing Systems 19}.

%\bibitem[\protect\citeauthoryear{Hua, Chang, Lin, and Weng}{Hua et~al.}{2024}]{hua24}
%Hua, H.-F., C.-J. Chang, T.-C. Lin, and R.~C.-H. Weng (2024).
%\newblock Rating of players by Laplace approximation and dynamic modeling.
%\newblock {\em International Journal of Forecasting\/}~{\em 40\/}(3), 1152--1165.

\bibitem[\protect\citeauthoryear{Huang, Weng, and Lin}{Huang
  et~al.}{2004}]{TKH04a}
Huang, T.-K., R.~C. Weng, and C.-J. Lin (2004).
\newblock A generalized {B}radley-{T}erry model: From group competition to
  individual skill.
\newblock {\em Advances in Neural Information Processing Systems\/}~{\em 17}.

\bibitem[\protect\citeauthoryear{Huang, Weng, and Lin}{Huang
  et~al.}{2006}]{TKH06a}
Huang, T.-K., R.~C. Weng, and C.-J. Lin (2006).
\newblock Generalized {B}radley-{T}erry models and multi-class probability
  estimates.
\newblock {\em Journal of Machine Learning Research\/}~{\em 7}, 85--115.

\bibitem[\protect\citeauthoryear{Ingram}{Ingram}{2021}]{ing21}
Ingram, M. (2021).
\newblock How to extend {E}lo: a {B}ayesian perspective.
\newblock {\em Journal of Quantitative Analysis in Sports\/}~{\em 17\/}(3),
  203--219.

\bibitem[\protect\citeauthoryear{James and Stein}{James and Stein}{1961}]{JS1961}
James, W. and C.~Stein (1961).
\newblock Estimation with quadratic loss.
\newblock In {\em Proc. Fourth Berkeley Symp. Math. Statist. Prob.}, Volume~1, pp.\  361--379.

\bibitem[\protect\citeauthoryear{Kovalchik}{Kovalchik}{2020}]{koval2020}
Kovalchik, S. (2020).
\newblock Extension of the elo rating system to margin of victory.
\newblock {\em International Journal of Forecasting\/}~{\em 36\/}(4),
  1329--1341.

\bibitem[\protect\citeauthoryear{Menke and Martinez}{Menke and
  Martinez}{2008}]{JEM08}
Menke, J.~E. and T.~R. Martinez (2008).
\newblock A {B}radley-{T}erry artificial neural network model for individual
  ratings in group competitions.
\newblock {\em Neural Computing and Applications\/}~{\em 17}, 175--186.

\bibitem[\protect\citeauthoryear{Minka, Tom and Cleven, Ryan and Zaykov, Yordan}{Minka et~al.}{2018}]{minka2018trueskill}
Minka, T., R. Cleven, and Y. Zaykov (2018).
\newblock {T}rueskill 2: {A}n improved bayesian skill rating system
\newblock {\em Technical Report\/}.

\bibitem[\protect\citeauthoryear{Nikolenko, and Sirotkin}{Nikolenko and Sirotkin}{2011}]{nikolenko2011new}
Nikolenko, S. and Sirotkin, A. (2011).
\newblock A new bayesian rating system for team competitions.
\newblock {\em Proceedings of the 28th International Conference on Machine Learning (ICML-11)\/}~, 601--608

\bibitem[\protect\citeauthoryear{Stefani}{Stefani}{2011}]{stef11}
Stefani, R. (2011).
\newblock The methodology of officially recognized international sports rating
  systems.
\newblock {\em Journal of Quantitative Analysis in Sports\/}~{\em 7\/}(4).

\bibitem[\protect\citeauthoryear{Stein}{Stein}{1981}]{st:es}
Stein, C. (1981).
\newblock Estimation of the mean of a multivariate normal distribution.
\newblock {\em Annals of Statistics\/}~{\em 9}, 1135--1151.

\bibitem[\protect\citeauthoryear{Stephenson, and Sonas}{Stephenson and Sonas}{2020}]{stephen2016}
Stephenson, A., and Sonas, J. (2016).
\newblock \textit{{P}layer{R}atings: Dynamic Updating Methods for {P}layer {R}atings Estimation.} URL \url{https://cran.r-project.org/web/packages/PlayerRatings/index.html}. R pakcage  version 1.1-0.

\bibitem[\protect\citeauthoryear{Weng and Lin}{Weng and Lin}{2011}]{wenglin}
Weng, R.~C. and C.-J. Lin (2011).
\newblock A {B}ayesian approximation method for online ranking.
\newblock {\em Journal of Machine Learning Research\/}~{\em 12}, 267--300.

\bibitem[\protect\citeauthoryear{Woodroofe}{Woodroofe}{1989}]{wo:ve89}
Woodroofe, M. (1989).
\newblock Very weak expansions for sequentially designed experiments: linear
  models.
\newblock {\em Annals of Statistics\/}~{\em 17}, 1087--1102.
\end{thebibliography}

\end{document}